\documentclass[sigconf,screen,nonacm]{acmart}
\usepackage{array,tabularx}

\setcopyright{none}
\acmDOI{}
\acmISBN{}
\makeatletter
\@ifundefined{hyxmp@parse@acmart}{}{\let\hyxmp@parse@acmart\relax}
\makeatother

\begin{document}
\title[MetaPlan]{MetaPlan: GenAI Scaffolding as Metacognitive Support in Task Management for University Students with ADHD}

\author{Zihao Zhu}
\affiliation{%
  \department{Department of Computer Science}
  \institution{City University of Hong Kong}
  \city{Hong Kong}
  \country{China}}
\email{zihaozhu9-c@my.cityu.edu.hk}

\author{Xiaoyu Zhang}
\affiliation{%
  \department{School of Creative Media}
  \institution{City University of Hong Kong}
  \city{Hong Kong}
  \country{China}}
\email{xiaoyu.zhang@cityu.edu.hk}

\author{Yu Xu}
\affiliation{%
  \department{Department of Computer Science}
  \institution{City University of Hong Kong}
  \city{Hong Kong}
  \country{China}}
\email{yuxu56-c@my.cityu.edu.hk}

\author{Yuhan Luo}
\affiliation{%
  \department{Department of Computer Science}
  \institution{City University of Hong Kong}
  \city{Hong Kong}
  \country{China}}
\email{yuhanluo@cityu.edu.hk}

\begin{abstract}
  University students with ADHD face task management challenges in self-directed academic work, placing demands on their metacognitive capacity to plan tasks, monitor progress, and adapt strategies. Generative AI (GenAI) can offer support but risks displacing effortful thinking through which metacognitive capacity develops. We developed MetaPlan, a task management tool that embeds GenAI scaffolding across task initiation, execution, and reflection to support metacognitive development by engaging students in reflection and decision-making. In a two-week deployment with 22 university students with ADHD, self-reported scores increased significantly for knowledge and regulation of cognition and four of five task-management items. Participants evaluated AI suggestions selectively, appropriated stuck-point reporting to clarify goals and express emotions, and identified previously unrecognized work patterns through AI dialogue about their behavioral traces. These findings inform the design of GenAI-enabled metacognitive support that helps students interpret task experiences and develop, evaluate, and adapt their own strategies.
\end{abstract}



\keywords{ADHD, task management, metacognition, generative AI, university students, metacognitive scaffolding, task initiation, human–AI interaction}

\begin{teaserfigure}
  \centering
  \includegraphics[width=0.80\textwidth]{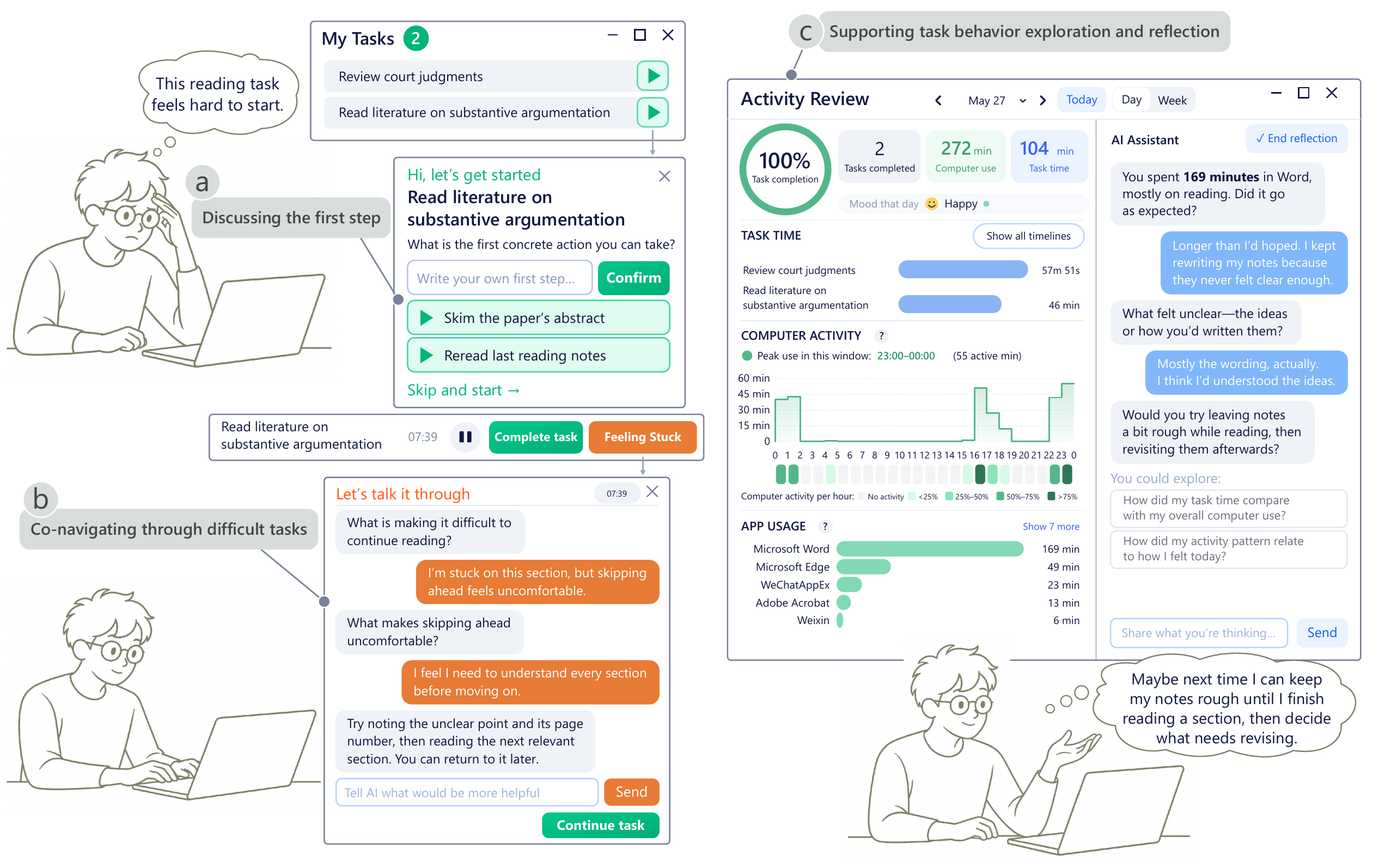}
  \caption[MetaPlan's metacognitive scaffolding across task initiation, execution, and reflection.]{MetaPlan supports students with ADHD in (a) adapting or skipping suggested first steps, (b) discussing obstacles with an AI agent and revising suggested next steps, and (c) reflecting on activity data through visualization and dialogue. Adapted from P5's interaction logs and interview.}
  \Description{An illustrative academic reading scenario with three labeled stages. In panel a, a student who finds it hard to start reading can select an AI-suggested first step, write their own, or skip the suggestion. In panel b, the student reports feeling stuck, explains a reluctance to skip an unclear section, and receives a suggestion to note the unclear point before reading the next relevant section. In panel c, a dashboard presents task completion, task time, computer activity, and app usage beside an AI dialogue. The student explains spending time rewriting notes and considers leaving notes rough while reading before deciding what to revise.}
  \label{fig:metaplan-teaser}
\end{teaserfigure}

\maketitle

\section{Introduction}
Attention-deficit/hyperactivity disorder (ADHD) affects a substantial proportion of university students. Earlier studies estimated that approximately 2--8\% of the college population had been diagnosed with ADHD~\cite{green2012we,dupaul2009college}, while more recent reports place this figure at 16--17\%, as awareness and recognition of ADHD have grown~\cite{adhdcollege,adhdstatistia}. For these students, university life can require greater independence in managing academic work and everyday responsibilities. The structure that previously organized their days (e.g., fixed schedules, external reminders, adult oversight) may be less available~\cite{nugent2014postsecondary, kwon2018difficulties}. At the same time, academic work often requires sustained focus and independent decisions about what a task demands and how to approach it~\cite{hamblet2014nine,apps2019role}. Research with university students reporting ADHD symptoms has documented difficulties maintaining routines, prioritizing tasks, and following through on plans~\cite{kwon2018difficulties}. These difficulties may hinder academic performance and progress toward degree completion~\cite{kwon2018difficulties,henning2022adhd}.

Existing support for young adults with ADHD has largely focused on adding external structure to their tasks, continuously monitoring their activities, or applying sensory stimuli to sustain concentration~\cite{sonne2016changing,moroyoqui2022smartasko,deprenger2010feasibility,cuber2024examining}. While these efforts show promise in supporting productivity, most rely on the system to provide and maintain that structure or stimulus, rather than helping individuals manage their own tasks and develop their own strategies over time~\cite{spiel2022adhd}.

Yet managing everyday tasks involves more than executing steps. It also requires knowing what a task demands, noticing when progress stalls, and adjusting plans and strategies accordingly~\cite{whatatodo2004,meyer2025stick,haraty2015change}. These capacities are collectively known as \textit{\textbf{metacognition}}, the awareness and regulation of one's own cognitive processes~\cite{flavell1976metacognitive}. In this light, metacognition offers a useful lens for shifting the design goal of task-management support from providing structure and instructions to helping students develop their own capacity to recognize task demands, monitor progress, and adjust strategies over time.

Recent advances in generative artificial intelligence (GenAI) create opportunities for enhancing metacognitive support. Unlike static prompts or fixed reminders, GenAI can engage users in back-and-forth dialogue, posing questions and offering feedback that adapt to what a user is working on~\cite{tankelevitch2024metacognitive,xia2026systematic}. Its capacity to process unstructured input also allows it to help users make sense of scattered or ambiguous task information, such as by surfacing patterns across a week of activity, or helping articulate a vague sense of being stuck into something specific enough to act on~\cite{zhu2026scaffolding, lowry2025leveraging, yilmaz2026supporting}.
However, these capabilities introduce a tension. As GenAI can instantly produce polished solutions, it may allow students to bypass the effortful thinking that supports metacognitive development. Prior research on AI-assisted learning has raised concerns about ``metacognitive laziness,'' where students offload cognitive work rather than engage in it~\cite{li2025how,ma2026double,fan2025beware,dizon2026assessing,qiao2025use}.

This concern informed the design of MetaPlan, a GenAI-powered task-management application for university students with ADHD. MetaPlan scaffolds task initiation, execution, and reflection. It invites students to consider what a task requires, what is getting in the way, and how they could adjust their strategies to overcome difficulties.
Here, we use the term \textit{university students} to refer to adults enrolled in undergraduate or postgraduate degree programs at universities. We conducted a 14-day field deployment with 22 university students diagnosed with ADHD, combining self-report measures of knowledge of cognition and regulation of cognition, system interaction logs, and post-study interviews to examine their metacognitive experiences. We asked the following research question. \textbf{\textit{How does GenAI scaffolding across task initiation, execution, and reflection shape the metacognitive processes of university students with ADHD?}} This question covers both whether students' metacognitive knowledge and regulation change over sustained use and how they experience and engage with the scaffolding.

From pre-study to post-study, students reported significant increases in both knowledge of cognition and regulation of cognition in task management. Self-reported ratings also changed significantly for four of the five task-management items (i.e., next-step clarity, distraction awareness, task re-engagement, reflection and adjustment). Our study revealed that, given the flexibility to skip or adapt AI-generated suggestions, participants actively evaluated their approaches and progress, and appropriated the stuck-point feature as an entry point for clarifying goals, sharing emotional struggles, and adjusting task strategies. When reflecting on their task data, conversational exploration with the AI agent helped them reconstruct task contexts and surface work routines they had not previously recognized.

This work makes three contributions to the HCI community: (1) the design and implementation of MetaPlan, a task-management tool for individuals with ADHD that uses GenAI to scaffold metacognition across task initiation, execution, and reflection; (2) an empirical understanding of how the metacognitive processes of university students with ADHD unfold in everyday task management with GenAI scaffolding; and (3) design implications for developing GenAI metacognitive scaffolds that support individuals with ADHD in task management while preserving agency and balancing cognitive burden.

\section{Related Work}
In this section, we first review task-management challenges and existing support for individuals with ADHD. Next, we examine the role of metacognition in task management. We then discuss the potential of GenAI to provide metacognitive support, particularly for neurodivergent users.

\subsection{Task Management in ADHD: Challenges and Existing Support}
Task management has been studied across multiple research domains, including ergonomics~\cite{funk1991cockpit}, cognitive science and psychology~\cite{diamond2013executive}, and HCI~\cite{whatatodo2004}. It is often researched as a practice by which individuals plan, organize, prioritize, and monitor a set of to-do items to achieve their goals~\cite{macan1994time}. Effective task management requires sustained self-regulation and executive functioning, such as the ability to initiate action, sustain effort, and adapt plans as circumstances change~\cite{dawson2018executive}.

For individuals with ADHD, difficulties in self-regulation and executive functioning can make conventional approaches to task management challenging~\cite{barkley1997behavioral,brown2008add,brown2013new,boonstra2005executive}.
Specifically, Barkley highlighted difficulties in working memory associated with ADHD, which may make it harder to hold goals or plans in mind while acting on them~\cite{barkley1997behavioral}.
Thus, when a task spans multiple sessions or requires holding several goals simultaneously, the plans and steps needed may be harder to retain and carry out~\cite{stelz2026impact}.
Additionally, researchers have found that the ability of individuals with ADHD to sustain effort toward a task depends more heavily on its immediate interest than on its long-term importance~\cite{brown2008add,brown2013new}. Therefore, sustaining attention over extended periods can be particularly difficult for them, especially for tasks that are not inherently engaging or immediately rewarding.

While most existing work on ADHD focuses on children, research has shown that ADHD symptoms often persist into adulthood and continue to shape individuals' daily functioning~\cite{boonstra2005executive, fuermaier2013complex}.
These symptoms can further intensify as individuals with ADHD enter university life, a transition that withdraws much of the external structure that previously compensated for these difficulties (e.g., parental reminders and fixed school schedules)~\cite{nugent2014postsecondary}. As the demands on independent planning and self-directed prioritization increase, Kwon et al. found that many university students with ADHD struggle with time management, irregular lifestyles, and dissatisfaction with academic performance~\cite{kwon2018difficulties}.

Prior work has explored multiple forms of task management support for the ADHD population~\cite{sonne2016changing, weisberg2014tangiplan, moroyoqui2022smartasko, deprenger2010feasibility}.
The most common approaches are adding external structure to their tasks, continuously monitoring their activities, or applying sensory stimuli to sustain their concentration~\cite{sonne2016changing, moroyoqui2022smartasko, deprenger2010feasibility, cuber2024examining}. For instance,
to support task planning and execution in young adults with ADHD, Moroyoqui et al. leveraged gesture and voice input on smartwatches to simplify task creation and tracking, accompanied by a glanceable display of a task list and summaries~\cite{moroyoqui2022smartasko}. DePrenger et al. leveraged motion sensing to design a portable smart pen that monitors attention during reading and engages users by sending haptic and lighting reminders when prolonged pauses are detected~\cite{deprenger2010feasibility}.
More recently, Cuber et al. studied a low-distraction virtual reality workspace incorporating visual stimulus from ADHD treatment, which significantly improved the homework completion, concentration, and motivation of university students with ADHD in their academic work~\cite{cuber2024examining}.

While these efforts showed promise in mitigating task management difficulties in individuals with ADHD, most rely on the system to directly provide and maintain a structure or stimulus (e.g., prompting routines, tracking activities, or issuing reminders) rather than supporting individuals to manage their own tasks and develop their own strategies~\cite{spiel2022adhd}.
This gap motivates our focus on metacognition in task-management support for individuals with ADHD, as described in the next section.

\subsection{Metacognition in Task Management}
The term ``metacognition'' was first coined by Flavell to describe individuals' awareness and regulation of their own cognitive processes~\cite{flavell1976metacognitive}, also known as ``thinking about thinking''~\cite{fisher1998thinking}.
Researchers later highlighted two key components of metacognition: \textit{metacognitive knowledge}, what individuals know about themselves as learners or actors~\cite{flavell1979metacognition}; and \textit{metacognitive skill} (or ability), the active regulatory process that applies one's metacognitive knowledge to daily planning, monitoring, and evaluation of behaviors~\cite{schraw1998promoting}.
Nelson and Narens' monitoring-control model further clarifies that this regulation operates as a continuous feedback loop: individuals track how an ongoing activity unfolds and use that information to guide what they do next~\cite{nelson1990metamemory}.

In task management for university students, metacognition plays a central role: metacognitive knowledge shapes one's understanding of what a task demands and which strategies are available~\cite{veenman2006metacognition}, while metacognitive skills support monitoring progress and adjusting strategies as circumstances change~\cite{schraw1995metacognitive}.
For university students with ADHD who face multiple academic tasks and everyday responsibilities, the demands on their task planning and execution are compounded by their difficulties in sustaining attention and limited working memory~\cite{weyandt2017neuropsychological}. Thus, cultivating metacognitive knowledge and skills becomes essential for this group~\cite{knouse2012isolating}.

Researchers in cognitive science and psychology have developed interventions aimed at enhancing metacognition among the ADHD population, including metacognitive therapy (MCT), which treats time management as a trainable skill through contingent self-reward and decomposing complex tasks into manageable parts~\cite{solanto2010efficacy}, and self-regulated learning approaches that help people notice, articulate, and manage their thoughts during complex problem-solving activities~\cite{azevedo2005scaffolding,quintana2005framework}. However, little research has explored how these intervention strategies can be operationalized through technology to offer more accessible support.
Prior work on technology support for individuals with ADHD in HCI, however, has largely approached these challenges through the lens of behavior regulation~\cite{spiel2022adhd}, designing systems that directly manage or intervene in users' behavior (e.g., through reminders and guidance) rather than supporting their metacognitive processes.
In part, supporting the development of metacognitive awareness and skills often requires engaging people in active thinking and reflection, which introduces additional cognitive load~\cite{wirth2025far}. Yet, minimizing cognitive load is often the goal in most HCI research, and tools built around direct behavioral regulation often prioritize frictionless execution~\cite{cox2016design}. In doing so, they inadvertently undermine the active thinking and reflection necessary for metacognitive development~\cite{braad2022improving}.
Although some task management systems have incorporated elements to enhance self-awareness or task understanding~\cite{colthorpe2019effect, winne2019nstudy}, they typically appeared as secondary features within designs oriented primarily around behavior regulation.

\subsection{Metacognition in the Era of Generative AI (GenAI)}

Generative AI (GenAI), with its unprecedented capacity to process and generate information, acts as a double-edged sword for metacognition. On the one hand, as GenAI can instantly produce polished solutions, it helps students bypass the learning curves and encourages them to passively offload their own thinking process~\cite{li2025how, ma2026double, fan2025beware, dizon2026assessing, qiao2025use}. Several studies have supported this ``metacognitive laziness'' phenomenon, wherein learners overly rely on automated outputs at the expense of self-monitoring and critical thinking~\cite{fan2025beware, li2025how}. For example, although improvement in task performance was observed, researchers found that students' ability to transfer what they learned with AI did not scale~\cite{fan2025beware}. This trend carries far-reaching consequences, as metacognitive laziness deprives individuals of the opportunity to practice building metacognitive awareness and skills, a loss that is highly detrimental to long-term cognitive development and independent problem-solving~\cite{dizon2026assessing}.

On the other hand, when intentionally designed to prompt rather than perform, GenAI can act as an interactive scaffold that pushes people to articulate goals, reflect on strategies, and actively engage in high-level planning~\cite{xia2026systematic, lowry2025leveraging, yilmaz2026supporting}.
Tankelevitch et al. outlined several ways to integrate metacognitive support into GenAI systems~\cite{tankelevitch2024metacognitive}. Lowry et al. provided empirical support for this approach~\cite{lowry2025leveraging}.
Through an eight-week intervention where a custom GenAI model engaged students in discussing their metacognitive strategies, the researchers observed an increase in students' metacognitive awareness, as well as enhanced ability to set goals and manage time~\cite{lowry2025leveraging}.
Likewise, a systematic review by Xia et al. identifies several forms of GenAI support for self-regulated learning, including personalized learning objectives; searching for, analyzing, and integrating resources; and learning strategy recommendation~\cite{xia2026systematic}.

In the past few years, we have seen neurodivergent populations already use GenAI for everyday cognitive and productivity support. Tazike et al. found that individuals with ADHD use AI as cognitive scaffolding for task initiation, personalize prompts to manage output structure, use AI as a low-pressure space for reflection, and negotiate boundaries around reliance~\cite{tazike2026helps}. By interviewing neurodivergent students (those with autism, ADHD, or obsessive-compulsive disorder (OCD)) about their GenAI use, Jamshed et al. identified a range of uses beyond cognitive support, such as focus maintenance and self-expression, highlighting the importance of GenAI's flexible and adaptive support forms~\cite{jamshed2025rethinking}.
Despite these efforts, existing work has primarily focused on documenting how people in this population adapt general-purpose GenAI tools to their everyday routines or on building task-management tools without an explicit focus on metacognitive support. This gap motivates our study.

\section{MetaPlan}
To explore how GenAI scaffolding shapes the metacognitive processes of university students with ADHD, we developed MetaPlan, a Windows desktop application, as a design probe.
Across task initiation, execution, and reflection, MetaPlan leverages AI to help students consider task demands and decide how to begin, monitor progress and articulate difficulties as work unfolds, and examine task records and prior strategies to inform future tasks.
This section describes our goals for designing MetaPlan, the system interaction flow, and implementation details.

\subsection{Design Goals}
We drew on theories of metacognitive knowledge and regulation~\cite{flavell1979metacognition,nelson1990metamemory} and findings from a prior co-design study of GenAI support for task management among university students with ADHD~\cite{zhu2026scaffolding} to formulate three design goals.
\subsubsection{\textbf{DG1. Embedding Metacognitive Thinking as the Task Unfolds}}
One challenge of maintaining metacognitive awareness during task management is the cognitive demand it inherently requires: continuously monitoring goals and progress~\cite{flavell1979metacognition, nelson1990metamemory,veenman2006metacognition}, reflecting on whether strategies are working, and adjusting approaches based on that reflection all increase the cognitive demands of the primary task~\cite{zimmerman2000attaining}.
As effort regulation among the ADHD population tends to depend more on a task's immediate interest than its importance, metacognitive awareness and regulation can feel disconnected from the task itself, easily becoming deprioritized when cognitive resources feel stretched~\cite{brown2013new,zhu2026scaffolding}. If the cognitive effort required to plan and reflect on tasks is perceived as too high, students are likely to abandon it entirely.

Our design therefore aims to embed metacognitive engagement (e.g., enhancing awareness of the self, the task, and strategies) as the task unfolds~\cite{zhu2026scaffolding}, making it part of the task rather than an ``extra task.''

\subsubsection{\textbf{DG2. Promoting Autonomy Through Guidance Rather Than Direction}}
When involving AI to support task management, it is critical to define the boundaries of its role. In university settings where students' task information is scattered across different sources~\cite{zhu2026scaffolding}, AI can help aggregate and organize that information efficiently. However, if the analysis and interpretation of task demands are delegated entirely to AI, it reduces opportunities for students to develop their own metacognitive awareness and regulation skills~\cite{dizon2026assessing}.

To preserve students' autonomy rather than fostering reliance on external assistance,
we position the AI agent in MetaPlan as a source of prompts rather than a coach or advisor, allowing users to refer to suggestions, negotiate with them, and determine their own approach based on what fits their situation. While helping users reflect on their challenges and explore possible strategies, the agent's responses should remain open to interpretation and adjustment, thereby guiding their thinking rather than directing them toward specific solutions.

\subsubsection{\textbf{DG3. Supporting Regulation Through Surfacing Situated Barriers}}
Metacognitive awareness does not automatically translate into regulation, in part because not all awareness is equally actionable. Individuals may recognize that progress has stalled without being able to identify what is causing it or what to do differently~\cite{knouse2012isolating}. For those with ADHD, difficulties in working memory and inhibitory control may make it harder to act on awareness in the moment, especially when task progress diverges from plans or expectations~\cite{barkley1997behavioral,boonstra2005executive,beheshti2020emotion}. We therefore focus on surfacing the barriers behind specific stuck points, attending not only to the task itself but also to users' underlying motivations, shifting awareness from a general recognition that progress has stalled toward a concrete understanding of what is blocking it and why resolving it matters.

\subsection{MetaPlan Interaction Flow}
\begin{figure*}[t]
    \centering
    \includegraphics[width=\textwidth]{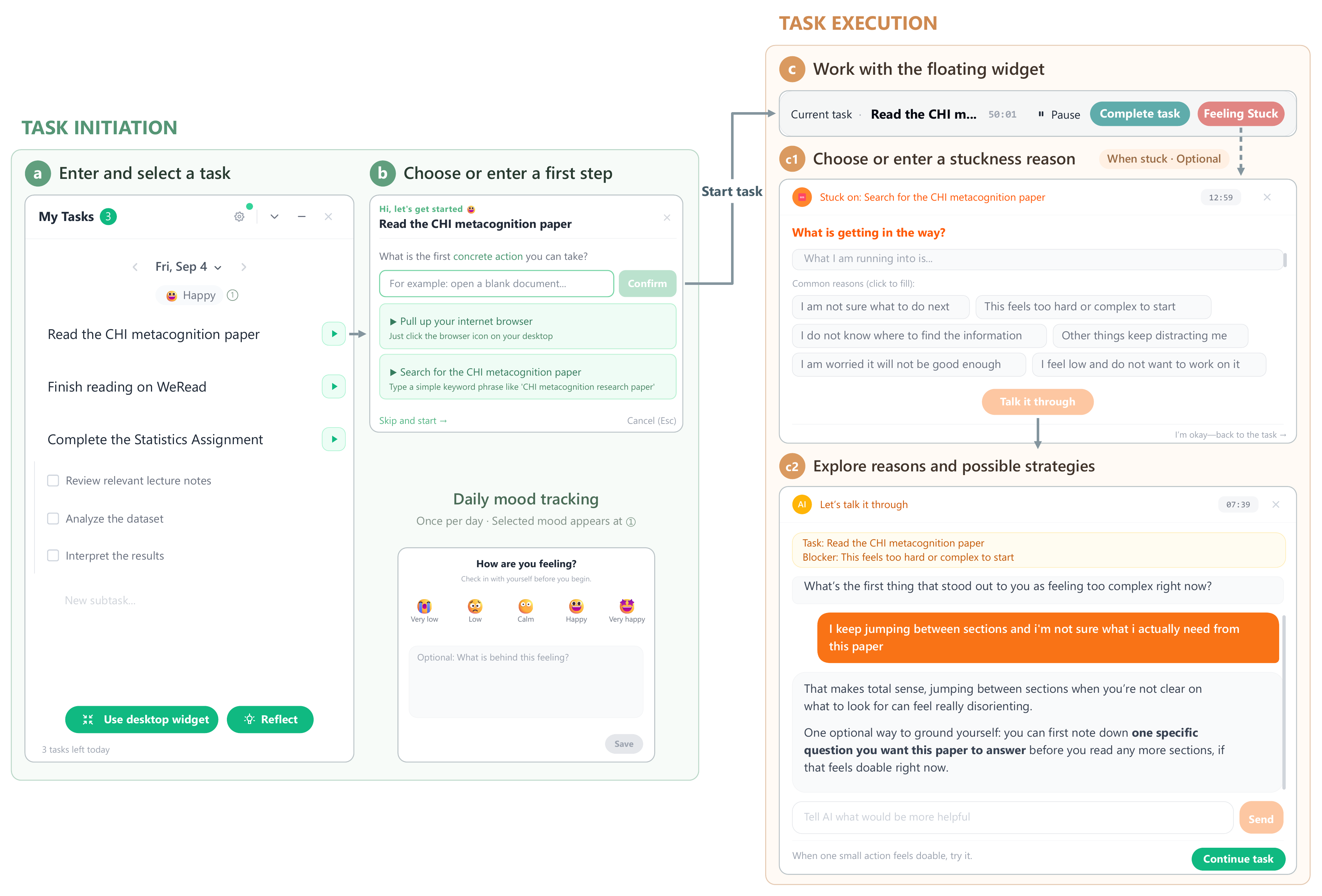}
    \caption{MetaPlan's interaction flow during task initiation and execution. (a) In the Task Hub, users can enter tasks and select one to begin. (b) Before starting a task session, users can choose an AI-suggested first step, enter their own, or skip this step. (c) During task execution, a movable floating widget displays the current task and elapsed time. If users feel stuck, they can click ``Feeling Stuck'' to open a support window, where they (c1) select or enter a reason for feeling stuck and (c2) discuss the difficulty and explore possible strategies with an AI agent. Below the first-step panel, the daily mood check-in lets users select their current mood and optionally add relevant context. The selected mood is displayed in the Task Hub.}
    \Description{An interaction flow with task initiation on the left and task execution on the right. In the initiation section, panel (a) shows the Task Hub beside panel (b), where users can choose an AI-suggested first step, enter their own, or skip it. Below panel (b), a daily mood check-in offers five mood options and an optional text field; a numbered marker identifies where the selected mood appears in the Task Hub. An arrow leads from panel (b) to the floating execution widget in panel (c). Selecting Feeling Stuck opens the optional support flow: panel (c1) for choosing or entering a reason, followed by panel (c2) for discussing the difficulty and exploring possible strategies with an AI agent.}
    \label{fig:metaplan-initiation-execution}
\end{figure*}

To address the above design goals, we built MetaPlan on the desktop to support task management across phases, from task planning and initiation to execution and reflection.
MetaPlan consists of three key interfaces: (1) a Task Hub that allows users to add tasks as a to-do list and to indicate the first step of the task they aim to begin with; (2) a floating widget that remains visible at the top of the screen during task execution, where users can track time spent on the current task, pause the task, and indicate either completion or being stuck; and (3) a reflection mode that displays visualizations of aggregated task data alongside an AI agent that prompts users to explore patterns in their task behavior. We incorporated multiple prompts for individuals to think about their task plans, challenges, and strategies across these interfaces (DG1).
The following describes these specific interface designs in MetaPlan. Figure~\ref{fig:metaplan-initiation-execution} illustrates the interaction flow during task initiation and execution.

\subsubsection{\textbf{Task Hub: TODOs \& First Step}}
The Task Hub is MetaPlan's primary interface for managing daily tasks (Figure~\ref{fig:metaplan-initiation-execution}, panels a and b).
At the start of each day, the user
can add new tasks or start a task from this list. When they click the start button next to a task, MetaPlan opens a small pop-up window asking them to specify the first step (``\textit{What is the first concrete action you can take?}'') by either selecting a pre-generated option or manually entering one. These options are generated by AI from the task description and user context or retrieved from the user's previous manual entries. For a task described as ``\textit{Write the Introduction},'' MetaPlan may suggest ``\textit{Open a blank document}'' or ``\textit{Write the first topic sentence}'' as the first step.
The selected first step will be carried over to the floating widget that monitors the task later on.
If the user feels the first-step suggestion does not fit their approach and does not want to enter their own first step, they can easily skip specifying a first step and start a task session directly. This ensures that they can start working without being pushed to follow the suggestions (DG2).

\subsubsection{\textbf{Task Monitoring Widget: Continuous Task Monitoring \& Stuck Points}}
When the user starts a task session, a small floating widget that displays the current task and time information stays at the top of the screen by default (see Figure~\ref{fig:metaplan-initiation-execution}, panel c).
Users cannot close the widget but can reposition it anywhere on the screen, so that they remain aware of their task progress without the widget obscuring their work (DG1).
The widget also provides controls for pausing the session, switching to another task, marking the first step as complete, or marking the task as complete (DG2). When the user completes the first step, the widget removes the first-step information and leaves the other information unchanged.

When the user is stuck, they can click the ``Feeling Stuck'' button on the widget to open a small pop-up window, where MetaPlan asks what the stuck points are and presents selectable reasons and an open-ended text field. Examples of these options are common task-management difficulties identified in prior research on ADHD (e.g., ``\textit{I am not sure what to do next}'' or ``\textit{This step is too difficult or complex}'')~\cite{zhu2026scaffolding}. After entering the stuck points, the user can discuss the underlying reasons and possible workarounds with an AI agent, articulating the source of their difficulty and providing relevant context (DG3).

\subsubsection{\textbf{Reflection Mode: Data Visualization \& AI Inquiry}}

\begin{figure*}[t]
    \centering
    \includegraphics[width=\textwidth]{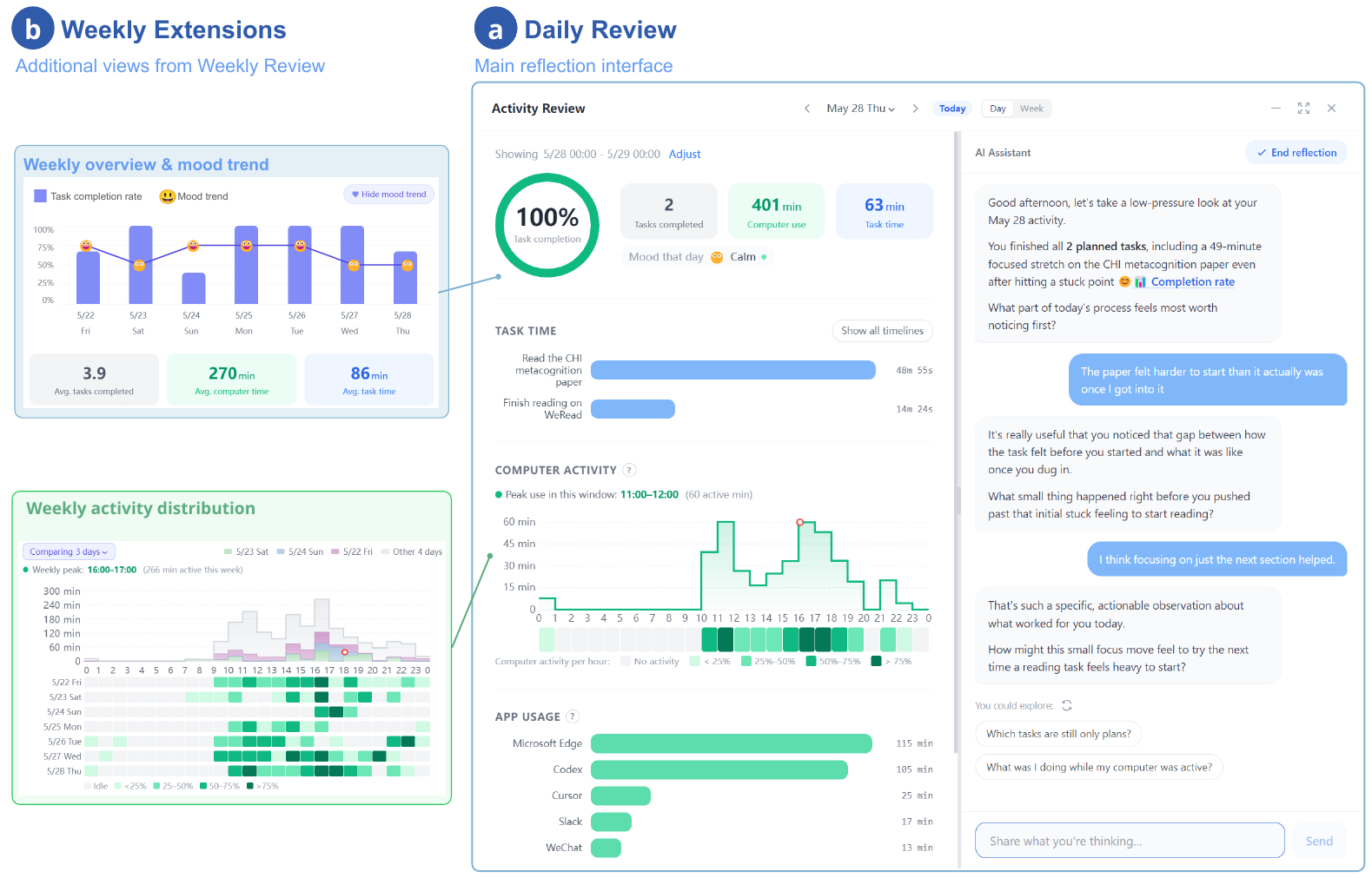}
    \caption{MetaPlan's daily and weekly reflection views. (a) Daily review presents task completion, time spent on tasks, computer activity, app usage, and mood records alongside an AI conversation. (b) Weekly extensions show daily completion rates, mood trends, and activity distributions across days. Red markers in the daily (a) and weekly (b) activity charts indicate logged stuck points and reveal the associated task and reported reason on hover. In the conversation, the AI refers to dashboard data, asks follow-up questions, and invites users to interpret their activity patterns, helping them review their task behaviors and think about future strategies. When the AI refers to a dashboard visualization, it is highlighted while the other elements are dimmed.}
    \Description{A composite of MetaPlan's reflection views. Panel (a), on the right, shows the daily review interface with a data dashboard on the left and an AI conversation on the right. The dashboard contains completion metrics, a mood record, task-time bars, an hourly computer-activity chart and heatmap, and app-usage bars. The example conversation progresses from an AI summary to a user's interpretation and an AI follow-up question. Panel (b), on the left, shows weekly extensions: completion-rate bars with a mood trend and activity distributions across days.}
    \label{fig:metaplan-reflection}
\end{figure*}

From the Task Hub, the user can access the reflection mode by clicking the ``Reflect'' button. To encourage users to engage with reflection mode, we also provide a daily in-app reminder scheduled in advance by the user. The reflection mode consists of two panels (Figure~\ref{fig:metaplan-reflection}). On the left side is a visualization dashboard that aggregates task data by day (daily view) or week (weekly view). These data include the user's time spent on each task, hourly computer activity, and computer app usage, providing a straightforward summary of their work routines and activity patterns (DG1).

On the right side is a conversation window with an AI agent, which highlights potential insights from the task data. Users can also engage in conversations around these data with the agent, asking questions, discussing challenges, recalling missing details, and seeking suggestions (DG1 \& DG3).
After each conversation, MetaPlan stores a summary (e.g., observed behavioral patterns and strategies the user intends to try). During later reflections, it selects stored summaries based on their relevance to current tasks and recency to connect current reflections with earlier observations and planned strategies.

\subsection{Implementation}
We implemented MetaPlan as a Windows-based desktop application, built with Electron and React~\cite{electronDocs,reactDocs}. We distribute the app as an installer that users can run on their own Windows computers.

MetaPlan used Doubao-series LLMs to support features that require analyzing unstructured data and generating content~\cite{volcengineArkDocs}. Specifically, \textit{doubao-seed-2-0-mini-260215} was used to generate first-step suggestions during task initiation, while \textit{doubao-seed-2-0-pro-260215} was used for stuck support during task execution and reflection dialogues. Additional contextual information, such as the user's profile (e.g., task management challenges and common work settings), task description, and current steps, was included in the prompts to generate situated model responses.

We used Electron's \texttt{powerMonitor} API~\cite{electronPowerMonitorDocs} to detect periods of activity and inactivity. The \texttt{get-windows} package~\cite{getWindowsNpm} retrieved the name and active status of the foreground application.
For privacy reasons, we recorded coarse-grained computer activity only without further details (e.g., when the user was browsing in Chrome, we did not track the names of the web pages or URLs).
The recorded data were first stored locally as JSON files and synchronized every 30 seconds to a Supabase PostgreSQL database~\cite{supabaseDatabaseDocs}. The research team restricted database access through account authentication and access control~\cite{supabaseAuthDocs,supabaseRlsDocs}. Before analysis, all data were de-identified and organized by participant ID.

\section{Method}
We first conducted a preliminary study to evaluate the feasibility of MetaPlan in real-world use, followed by interviews with ADHD experts. We then refined MetaPlan based on this feedback before proceeding to the formal study. All study activities were approved by the ethics review committee of the authors' institution.
\subsection{Preliminary Evaluation and Design Updates}
\subsubsection{\textbf{Pilot Test with ADHD Students}}
We invited two university students who had documented ADHD diagnoses and were interested in improving their task-management practices to join the pilot test. Following the same procedure planned for the formal study, participants installed MetaPlan on their computers, completed onboarding and initial setup, and used MetaPlan for task management on a daily basis for five consecutive workdays, during which they were asked to explore all the interactive features in MetaPlan. At the end of the five-day test, they joined a debriefing interview to share their experience.
Each student participant received RMB 100 as compensation.

\subsubsection{\textbf{Expert Interviews}}
With the feedback and use cases collected from these two pilot participants, we interviewed three ADHD experts (one ADHD intervention specialist and two certified ADHD coaches).
We used screenshots and examples from the student pilot to introduce MetaPlan's first-step suggestions, stuck-point support, and reflection features. To examine how these features worked in practice, experts specified what they wanted to try in MetaPlan. We carried out their requests using the prototype on a shared screen, while they observed and commented on its behavior, including the AI's responses.
Each expert interview lasted about 70 to 90 minutes, and each expert participant received RMB 250 as compensation.

\subsubsection{\textbf{Feedback \& Design Updates}}
Overall, the student participants found MetaPlan helped them better plan, monitor, and execute tasks, but also identified two major limitations. First, when they clicked the ``Feeling Stuck'' button, they found the AI suggestions were often
generic or did not align with the current task context (e.g., ``Do some initial preparation'' or ``Start with an easier part of the task''). Second, in reflection mode, while finding the visualizations of task data useful for recalling time allocation, both participants found the AI-generated highlights were too obvious without surfacing trends or outliers that were more difficult to identify from the visualizations. They provided several suggestions regarding what they would like to see from the highlights, such as tasks that had been neglected for a long time, or shifts in their activity times.

The experts' feedback was consistent with that of the student participants. Additionally, the three experts highlighted that when participants felt stuck,
the AI agent should avoid making assumptions or judgments about what might have happened, but support users in interpreting their own experiences with more emotional support. They recommended shortening AI responses to facilitate information exchange and adding a simple ``mood tracker'' to help participants stay aware of their feelings and emotional states.

Drawing from these preliminary findings, we refined the design of MetaPlan by: 1) expanding the options of possible stuck points (including system memory to retrieve the individual's historical input), and making the AI agent ask follow-up questions regarding the reasons behind feeling stuck; 
2) improving the AI-generated highlights in the reflection mode, aggregating past interaction logs to surface latent trends; 3) revising the prompts sent to the AI agent to make its responses more concise, empathetic, and nonjudgmental;
4) adding a ``mood tracking'' entry where participants indicate how they feel before proceeding to the Task Hub (Figure~\ref{fig:metaplan-initiation-execution}), with this information incorporated into the reflection view alongside task completion and activity usage (Figure~\ref{fig:metaplan-reflection}).

\subsection{Formal Study}
The formal study involved 22 students with ADHD who used MetaPlan for two consecutive weeks and then took part in debriefing interviews. The study did not involve a control group for two reasons. First, our RQ aims to understand how GenAI scaffolding shapes students' metacognitive processes, rather than to compare its efficacy with a non-AI version. Second, a fair comparison condition eliminating confounding factors was difficult to build because a version of MetaPlan without GenAI would differ not only in whether responses are generated but also in their responsiveness and personalization, while participants’ existing tools varied substantially in form and use.

\subsubsection{\textbf{Participants \& Recruitment}}
We recruited participants through popular Chinese social media platforms (RedNote and ADHD-related QQ groups). Participants were eligible if they (1) were at least 18 years old and currently enrolled as undergraduate or graduate students at a university; (2) had received a formal ADHD diagnosis and could provide supporting medical documentation (e.g., diagnostic certificate, prescription, or doctor’s note); (3) had used paper-based or digital task-management tools at least once per week during the three months before the study; and (4) used a Windows computer for academic or work-related activities for an average of at least four hours per day. Twenty-five individuals met the criteria. Three withdrew during the study due to competing commitments, such as exams and internships, leaving 22 participants who completed the study (Table~\ref{participants_demographics}), including 13 women, eight men, and one non-binary participant. Participants ranged in age from 19 to 28 (\textit{M} = 22.55, \textit{SD} = 2.36). Among the participants, there were 13 undergraduate students, seven master’s students, and two PhD students. We obtained informed consent from all participants before the study. Participants who completed all study procedures received RMB 300 as compensation.

\begin{table*}[tbp]
\footnotesize
\centering
\caption{Participants' demographic information.}
\label{participants_demographics}
\Description{A table with one row for each of 22 participants, P1 through P22. Columns list gender and age, degree stage and year, academic major, time since ADHD diagnosis, current ADHD-related medication use, and co-occurring conditions. Participants are aged 19 to 28 and include undergraduate, master's, and doctoral students. Medication use is marked Yes or No, and dashes appear in cells without a listed co-occurring condition.}

\setlength{\tabcolsep}{2pt}
\renewcommand{\arraystretch}{1.08}

\begin{tabularx}{\textwidth}{
    @{}
    l
    >{\centering\arraybackslash}p{1.2cm}
    >{\centering\arraybackslash}p{1.8cm}
    >{\raggedright\arraybackslash}p{3.6cm}
    >{\centering\arraybackslash}p{1.8cm}
    >{\centering\arraybackslash}p{1.75cm}
    >{\raggedright\arraybackslash}X
    @{}
}
\toprule

\textbf{ID} &
\shortstack[c]{\textbf{Gender/}\\\textbf{Age}} &
\shortstack[c]{\textbf{Stage/}\\\textbf{Year}} &
\textbf{Major} &
\shortstack[c]{\textbf{Time Since}\\\textbf{Diagnosis}} &
\textbf{Medication} &
\textbf{Co-occurring Conditions} \\

\midrule

P1  & F/19  & UG/2nd     & Financial Engineering
    & 3--5 yrs & Yes & Anxiety disorder \\

P2  & F/25  & Master/3rd & Management
    & 1--2 yrs & Yes & --- \\

P3  & F/20  & UG/2nd     & Robotics Engineering
    & $<$ 1 yr & Yes & --- \\

P4  & F/22  & UG/4th     & Clinical Medicine
    & 1--2 yrs & No & Depression, tic disorder \\

P5  & F/28  & Ph.D./1st  & Law
    & $<$ 1 yr & No & --- \\

P6  & F/21  & UG/2nd     & Digital Media Technology
    & $<$ 1 yr & No & --- \\

P7  & F/21  & UG/3rd     & English
    & 3--5 yrs & No & Depression, anxiety disorder, bipolar disorder \\

P8  & F/25  & Master/3rd & Chinese Materia Medica
    & $<$ 1 yr & No & --- \\

P9  & F/24  & Master/1st & Artificial Intelligence, Ethics and Society
    & $<$ 1 yr & Yes & Anxiety disorder \\

P10 & F/25  & Master/2nd & Applied Psychology
    & 1--2 yrs & Yes & Depression, anxiety disorder \\

P11 & F/22  & UG/4th     & Architecture
    & 1--2 yrs & Yes & Anxiety disorder \\

P12 & M/26  & Ph.D./5th  & Information and Communication Engineering
    & 1--2 yrs & Yes & Depression \\

P13 & F/22  & UG/3rd     & Law
    & $<$ 1 yr & Yes & Depression, anxiety disorder, obsessive-compulsive disorder, bipolar disorder \\

P14 & F/22  & UG/4th     & Chemical Biology
    & 1--2 yrs & No & --- \\

P15 & M/24  & Master/2nd & Computational Media and Arts
    & 1--2 yrs & No & --- \\

P16 & M/25  & Master/1st & Intelligent Science and Technology
    & 1--2 yrs & Yes & --- \\

P17 & M/20  & UG/3rd     & International Business
    & 3--5 yrs & No & --- \\

P18 & NB/22 & UG/2nd     & Public Administration
    & 1--2 yrs & Yes & Autism spectrum disorder, bipolar disorder \\

P19 & M/22  & Master/1st & Applied Psychology
    & 3--5 yrs & Yes & --- \\

P20 & M/21  & UG/2nd     & Financial Management
    & $<$ 1 yr & Yes & --- \\

P21 & M/20  & UG/2nd     & Computer Science
    & $<$ 1 yr & Yes & --- \\

P22 & M/20  & UG/3rd     & Software Engineering
    & 1--2 yrs & No & --- \\

\bottomrule
\end{tabularx}

\par\smallskip

\parbox{\textwidth}{
\footnotesize
\raggedright
\textit{Note.}
UG = undergraduate student;
NB = non-binary;
Ph.D. = doctoral student.
Medication indicates current ADHD-related medication use.
}

\end{table*}

\subsubsection{\textbf{Onboarding}}
We conducted group-based onboarding sessions via Tencent Meeting (3--5 participants per session). During each session, we explained the study goals and procedure, demonstrated the key features of MetaPlan and interaction flow, and explained the types of data to be collected during the study.
At the end, we provided each participant with an account and the installation package of MetaPlan. Then the first author verified that each participant had installed MetaPlan on their own computer, filled out their profile information (e.g., age, gender, major, and task management goals), and set a reminder to use MetaPlan every day. We also confirmed that the application ran properly on their computers. In case participants forgot the study procedure or how to access specific features in MetaPlan, we provided a PDF user guide with written instructions and links to interaction demonstrations. Participants could contact the research team if they encountered technical problems.

\subsubsection{\textbf{Pre-study Questionnaire}}~\label{pre-measure}
After installation and initial setup, participants completed a five-item check-in assessing their perceived task-management abilities, informed by the brief self-reports used in Meyer et al.’s field study of AIRBar~\cite{meyer2025stick}. The check-in covered task prioritization, next-step planning, monitoring, re-engagement, and reflection (see Appendix~\ref{app:task-management-check-in} for the items and response format). Participants also completed the 19-item Metacognitive Awareness Inventory (MAI-19), a shortened version of the original 52-item MAI~\cite{schraw1994assessing}. This self-report measure assesses knowledge of cognition (8 items) and regulation of cognition (11 items). We adapted the 19 learning-related items from Harrison and Vallin to the task-management context~\cite{harrison2018evaluating}.
 Specifically, we adjusted the wording of each item from its original version to ask about how participants understood and approached their academic and work tasks (e.g., from knowing what a teacher expects students to learn to knowing a task's requirements and expected deliverables; from awareness of study strategies to awareness of strategies used when working on tasks). Similar adaptation has been seen in prior research for workplace metacognition assessment~\cite{fontana2015measuring}.
 Before administering the questionnaire, the research team reviewed the revised items for clarity and consistency against their original meaning. We retained all 19 items and their domain assignments, with the aim of preserving the questionnaire's focus on awareness and regulation of cognitive strategies. Appendix~\ref{app:mai-adaptation} presents the original and adapted items side by side. 
We used MRCML to estimate reliability at both assessments, following the MAI-19 development study~\cite{harrison2018evaluating}. We also calculated Cronbach's \(\alpha\) for each subscale separately at pre-study and post-study. Given our small sample (\(N = 22\)), we treat these estimates as exploratory and report the results and estimation limitations in Appendix~\ref{app:mai-adaptation}.

\subsubsection{\textbf{Two-week Field Deployment}}
Participants began the 14-day field deployment the day after completing onboarding. During this period, they used MetaPlan to manage daily tasks related to their studies or work. Each week, participants were required to use MetaPlan on at least four days and open the reflection window on at least three days.

We tracked app use and sent reminders to participants who had not used MetaPlan for three consecutive days. The first author also reviewed participants' conversations with the AI during deployment and would contact them if their messages raised concerns about their well-being. On Day~8, we followed up with participants about any technical issues, reminded them to continue using MetaPlan in the second week, and asked them to complete the task-management ability check-in again.

\subsubsection{\textbf{Post-study Questionnaire \& Debriefing Interviews}}
After the 14-day field deployment, participants completed the task-management ability check-in and MAI-19 again for the post-study comparison. The same 19 adapted MAI-19 items were used at both assessments. Then all 22 participants took part in a 60--90-minute semi-structured interview via Tencent Meeting. Before each interview, we reviewed the participant's usage logs and conversation transcripts with the AI agent during stuck points and reflection phases, and discussed some selected episodes from these records with the participant as a way to help them recall the interaction contexts.

The interviews focused on participants' overall experience with MetaPlan, as well as their everyday task-management challenges and strategies. For each selected episode, we asked why participants acted as they did, how they evaluated the AI's responses, and what they did afterward. We also invited suggestions for improving MetaPlan. All interviews were audio-recorded and transcribed for analysis.

\subsection{Data \& Analysis}

The formal study collected three types of data from participants: questionnaire data (demographic information, pre- and post-study MAI-19 assessments, and task-management ability check-ins), behavioral logs (e.g., tasks planned and marked complete, logged stuck points, and conversations with the AI agent), and post-study interview transcripts.

\subsubsection{\textbf{Quantitative Analysis}}
We first examined changes in both MAI-19 dimensions between the pre-study and post-study assessments. We calculated separate mean scores for knowledge of cognition and regulation of cognition. All 22 participants provided complete responses to all 19 items at both assessments. For each dimension, we assessed the normality of participants' change scores using Shapiro--Wilk tests. The tests did not indicate significant departures from normality for either knowledge of cognition (\(W = .960, p = .491\)) or regulation of cognition (\(W = .946, p = .263\)). We therefore used paired-samples \(t\)-tests as the primary analyses, applying Holm correction across the two dimensions and reporting \(d_z\) as the paired effect size. We also conducted Wilcoxon signed-rank tests as sensitivity analyses. For the five task-management ability items, given their ordinal nature, we examined changes across Day~1, Day~8, and Day~15 using Friedman tests, reporting Kendall's \(W\) as the effect size and applying Holm correction across the five omnibus tests. For significant omnibus effects, we conducted pairwise Wilcoxon signed-rank tests with Holm correction within each item.

We also conducted exploratory participant-level analyses examining associations between task completion rates and the two post-study MAI-19 dimensions and five Day~15 task-management ratings. We used Spearman correlations with two-sided permutation tests and Holm correction for the seven comparisons.

Our analysis of MetaPlan's interaction logs combined descriptive and longitudinal analyses. We used descriptive statistics to characterize how participants used MetaPlan across task initiation, execution, and reflection (e.g., first-step selections, logged stuck points, and visits to the reflection views). For stuck-point conversations, we measured the time from the participant’s return to the execution widget to the next recorded stopping event, such as a pause, a completed task step, or another stuck point. To examine longitudinal changes, we used an event-level logistic regression for first-step selection and a participant-day negative binomial regression for the daily number of logged stuck points. In both models, deployment day was the predictor, with standard errors clustered by participant.

\begin{figure*}[t]
    \centering
    \includegraphics[width=0.91\linewidth]{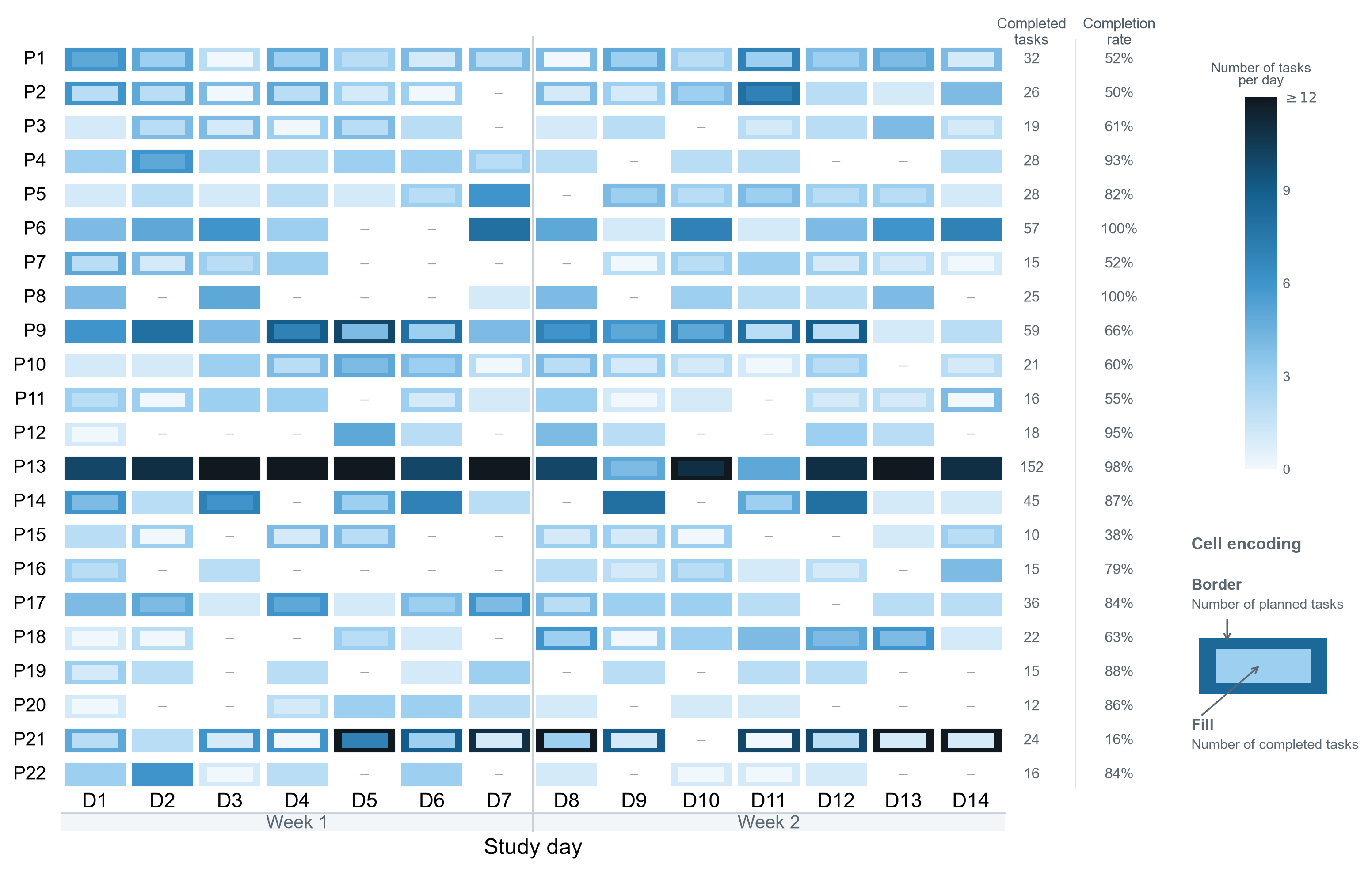}
    \caption{Participants' planned and completed tasks throughout the study. Participants' overall completion rates averaged 72.26\% (\textit{SD} = 22.42 percentage points). Border color indicates the number of planned tasks, while fill color indicates the number of completed tasks, using the same color scale. For example, P21 listed 27 tasks on Day~13 but marked only one as completed.
    }
    \Description{A participant-by-day matrix for P1 through P22 across D1 through D14. Each cell uses border color for the number of planned tasks and fill color for the number of completed tasks, with darker colors indicating larger counts on a shared scale. A single unnumbered example cell in the legend has arrows identifying the border and fill. Two right-hand columns report each participant's total completed tasks and overall completion rate.}
    \label{fig:taskcompletion}
\end{figure*}

\subsubsection{\textbf{Qualitative Analysis}}
To understand students' metacognitive experiences with MetaPlan, we triangulated the interview transcripts with the qualitative data gathered from participants' interaction logs (i.e., selection or manual entries of first steps and reasons for being stuck, conversations with the AI agent), using a bottom-up thematic analysis approach~\cite{braun2006using}. The analysis covered all phases of interacting with MetaPlan for task management, including what plans participants made and how they started tasks, made progress, became stuck, and reflected on their task behaviors captured by MetaPlan. We developed the initial codes inductively from participants' accounts.

Two researchers first independently read and coded the interview transcripts of the same three participants who exhibited distinct preferences and behaviors in using MetaPlan. During this initial familiarization and coding process, they frequently referred to the participants' interaction logs linked to relevant interview passages. These materials helped reconstruct the interaction contexts, ensuring that our interpretations of participants' experiences were grounded in their actual interactions with MetaPlan. These logs thus served to contextualize the interview data rather than as a separate corpus for thematic coding.
Next, the two researchers compared their initial codes, consolidated overlapping or closely related codes, and discussed differences in interpretation. These codes were later discussed within the entire research team, through which we decided to center the analysis around participants' task initiation, execution, and reflection phases, along with the emotional struggles and regulation experiences that they commonly raised.
The first author then coded the remaining 19 interview transcripts, noting new insights that emerged during this process.

The coding process produced 708 codes (e.g., ``describing a difficulty more precisely as a stuck-point conversation progressed'' and ``thinking through subsequent steps after seeing a first-step suggestion''). The research team then worked together to iteratively group related codes into candidate themes, which were reviewed and refined against the coded data and the raw dataset. Finally, we examined the resulting themes through the lens of metacognition theory, focusing on what participants understood about their own working patterns, task demands, and available strategies, and how they monitored their progress and adjusted their approaches to task management.

\section{Findings}
Across the 14-day study, participants recorded 1,024 tasks and marked 691 as completed. Participants completed an average of 2.24 tasks per participant per day (\textit{SD} = 2.15, range = 0.71--10.86). Participants' overall completion rates averaged 72.26\% (\textit{SD} = 22.42 percentage points, range = 15.69--100\%). Figure~\ref{fig:taskcompletion} shows the number of tasks participants planned and completed each day.
Participants spent an average of 132.15 minutes per day on tasks (\textit{SD} = 63.63, range = 55.10--269.54). MetaPlan also recorded an average of 177.96 minutes of active computer use per participant per day (\textit{SD} = 121.05, range = 37.30--443.56) and 9.50 applications used per day (\textit{SD} = 5.37, range = 2.29--26.00).
Over the study period, all 22 participants logged their mood daily. 

\begin{figure*}[t]
    \centering
    \includegraphics[width=\linewidth]{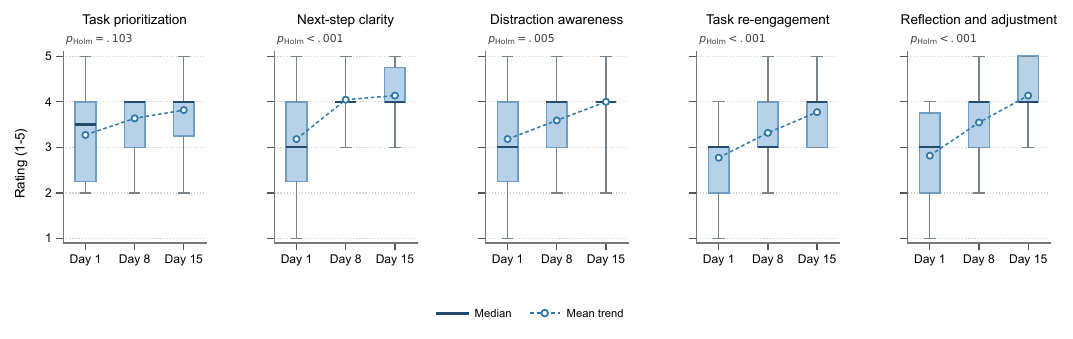}
    \caption{Self-reported task-management ratings on Day~1, Day~8, and Day~15. Boxes show interquartile ranges, and whiskers indicate observed minima and maxima. Panel annotations report \(p\)-values from Friedman tests comparing the three time points, with Holm correction across the five abilities.}
    \Description{Five side-by-side box-plot panels compare task prioritization, next-step clarity, distraction awareness, task re-engagement, and reflection and adjustment on Day 1, Day 8, and Day 15. Connected mean points show the direction of change over time, and each panel reports a Holm-adjusted p-value.}
    \label{fig:weekly-check-in}
\end{figure*}

\subsection{Metacognitive Changes with MetaPlan}

\subsubsection{\textbf{Knowledge \& Regulation of Cognition}}
The results for the MAI-19 (described in Section~\ref{pre-measure}) showed that participants' scores for knowledge of cognition (metacognitive knowledge) in task management increased significantly from the pre-study assessment (\(M = 3.17, SD = 0.48\)) to the post-study assessment (\(M = 3.70, SD = 0.37\), \(t(21) = 4.31, p_{\mathrm{Holm}} < .001, d_z = 0.92\)). Their scores for regulation of cognition (metacognitive regulation) also increased significantly from the pre-study assessment (\(M = 3.46, SD = 0.59\)) to the post-study assessment (\(M = 3.80, SD = 0.37\), \(t(21) = 2.97, p_{\mathrm{Holm}} = .007, d_z = 0.63\)). The Wilcoxon signed-rank tests yielded consistent results (knowledge of cognition: \(p = .001\), regulation of cognition: \(p = .014\)). The increase in knowledge of cognition scores should be interpreted in the context of the internal consistency estimates for this subscale at both assessments (Appendix~\ref{app:mai-adaptation}).

\subsubsection{\textbf{Self-Reported Task-Management Ratings}}
Across Day~1, Day~8, and Day~15, Friedman tests showed significant changes in four of the five self-reported task-management ratings: next-step clarity, distraction awareness, task re-engagement, and reflection and adjustment. Figure~\ref{fig:weekly-check-in} shows the ratings across the three time points.
Specifically, participants' ratings of next-step clarity increased from Day~1 to Day~8 (\(\Delta M = .86\), \(p_{\mathrm{Holm}} = .004\)) and were also higher on Day~15 than on Day~1 (\(\Delta M = .95\), \(p_{\mathrm{Holm}} = .004\)), while ratings on Day~8 and Day~15 did not significantly differ (\(\Delta M = .09\), \(p_{\mathrm{Holm}} = .527\)). Participants' ratings of task re-engagement similarly increased from Day~1 to Day~8 (\(\Delta M = .55\), \(p_{\mathrm{Holm}} = .034\)) and were higher on Day~15 than on Day~1 (\(\Delta M = 1.00\), \(p_{\mathrm{Holm}} = .002\)), while ratings on Day~8 and Day~15 did not significantly differ (\(\Delta M = .45\), \(p_{\mathrm{Holm}} = .064\)). For distraction awareness, ratings did not significantly differ between Day~1 and Day~8 (\(\Delta M = .41\), \(p_{\mathrm{Holm}} = .089\)), but were higher on Day~15 than on both Day~8 (\(\Delta M = .41\), \(p_{\mathrm{Holm}} = .025\)) and Day~1 (\(\Delta M = .82\), \(p_{\mathrm{Holm}} = .009\)).
In addition, participants' ratings of task reflection and adjustment increased from Day~1 to Day~8 (\(\Delta M = .73\), \(p_{\mathrm{Holm}} = .029\)) and from Day~8 to Day~15 (\(\Delta M = .59\), \(p_{\mathrm{Holm}} = .029\)).
However, we found that participants' task-prioritization assessment did not significantly differ across Day~1, Day~8, and Day~15 (\(p_{\mathrm{Holm}} = .103\), \(W = .10\)).

\subsubsection{\textbf{Task Completion in Relation to Metacognition \& Task-Management Abilities}}
We further examined associations between participants' overall task completion rates and their post-study MAI-19 scores and Day~15 task-management ratings. At the participant level (\(N = 22\)), completion rates were positively correlated with post-study knowledge of cognition (\(r_s = .210\)) and regulation of cognition (\(r_s = .191\)). Correlations with the five task-management ratings ranged from \(-.168\) to \(.314\). None of the seven associations reached statistical significance after Holm correction (Table~\ref{tab:completion-associations}). These results did not provide clear evidence that higher task completion rates were associated with higher self-reported metacognitive awareness or task-management ratings.

\subsection{Metacognitive Experience with MetaPlan}
During the study, we found that participants did not simply follow the task management structure offered by MetaPlan. Instead, they actively engaged in metacognitive thinking by appropriating the task flow to fit their own working rhythms and extending the AI's suggestions based on their self-evaluations. These observations complement the self-reported findings.
While participants generally found MetaPlan effective in helping them develop productive task-management practices, we also observed cases where the support fell short or needed improvement.
Here, we organize these findings across three task management phases: initiation, execution, and reflection.

\subsubsection{\textbf{Task Initiation: Evaluating and Extending First-Step Suggestions}}
Our study collected 599 valid task-initiation events. In 349 (\(58.3\%\)) of these events, participants selected the first steps suggested by MetaPlan, including 229 AI-generated suggestions and 120 memory-based suggestions derived from participants' previous manual entries of first steps. Among the 22 participants, 11 (50\%) selected first steps suggested by MetaPlan in more than 66\% of their task-initiation events, seven did so in 33--66\% of events, and the remaining four in fewer than 33\%.
In cases where participants skipped these suggestions, they either entered their own first step or proceeded directly to the task without specifying one.
The logistic regression showed that there was no statistically significant change in the likelihood of selecting a first step suggested by MetaPlan as the study progressed (\(\mathrm{OR} = 0.997, p = .946\)).

During the interviews, we found that participants evaluated these first-step suggestions against their own understanding of the task demands, the effort required to begin, and their working habits. In the following, we report the situations where participants adopted, skipped, and extended these suggestions.

\textbf{\textit{Suggestion adoption}}: The selected first-step suggestions mainly fell into three types: accessing task resources (212, 60.7\%, e.g., ``\textit{Open the Xuexitong app}''), preparing the work environment (82, 23.5\%, e.g., ``\textit{Pick up a pen and place it on the desk}'' or ``\textit{Open the curtains and the window}''), and taking an initial task action (55, 15.8\%, e.g., ``\textit{Adjust the order of the paragraphs}''). In interviews, participants described how a suggested first step made it easier to begin (\(n = 15\)), as the following two cases illustrate. The first case is when they genuinely did not know how to begin a task, as P6 explained, ``\textit{When I feel lost or do not know how to begin, it can give me a relatively clear suggestion and help me figure out what my first step should be.}'' The second case is when they understood the task goal but found the scale of the task difficult to start. For instance, P1 referred to a task that involved studying a 200-page PowerPoint deck, and described how the suggested first step ``\textit{opening the materials}'' made it easier to begin: ``\textit{When I think about having to study that PowerPoint with more than 200 slides, I feel miserable. The AI suggested that I start by opening it, and that was a good step (...).}'' In the former case, the suggestion reduced their uncertainty about what to do first; in the latter, it narrowed the demands to a small, actionable step that reduced the perceived effort required to get started.

\textbf{\textit{Suggestion skipping}}: While breaking a large task into smaller steps can make initiation feel more attainable, participants sometimes found the suggested steps too small to create momentum. P12 described some suggestions as ``\textit{ (the suggestions is) a bit too lightweight. Even after doing it, you could still choose not to continue with what comes next.}''
In other cases, these suggestions did not always fit the way that participants approached the task in practice, as P12 added: ``\textit{For many design- or development-oriented projects, I actually start with GPT (...) It might tell me to open the design application. But my actual first step is to open a browser and discuss the task with GPT first.}'' The usefulness of these suggestions also depended on when participants used MetaPlan and how much guidance they needed. Some participants had already started preparing for or working on a task before seeing the first-step suggestion (\(n = 6\)). For example, P15 sometimes opened MetaPlan after they had begun working on a task. P18 gradually stopped using the feature because a single suggested step offered too little guidance for complex academic tasks. They wanted support through subsequent steps.

\textbf{\textit{Suggestion extension}}: Besides serving as ``suggestions,'' these first steps sometimes also prompted participants to think through subsequent actions (\(n = 3\)). As P6 explained, ``\textit{Sometimes I would use the suggested first step to think about what I should do next.}'' P13 described a similar experience after accepting an AI-suggested first step to open the textbook: ``\textit{Once I open the textbook, the next thing I naturally do is open the corresponding lecture video and start watching it. Once I open the practice book, I can continue working on the exercises.}'' In these cases, the suggested first step served as a cue for participants to look beyond the immediate action and work out how to proceed with the task.

\subsubsection{\textbf{Task Execution: Stuck Points as an Entry to Clarification, Expression, and Adjustment}}

When executing the tasks, participants logged 145 stuck points with MetaPlan. Among these stuck points, there were 112 cases (\(77.2\%\)) where they entered a brief support conversation with an AI agent. During the conversations, participants described the reason behind the stuck points using their own words in 66 cases (\(58.9\%\)) and selected a reason provided by MetaPlan in 46 cases (\(41.1\%\)). Participants returned to the execution widget after all 112 conversations. The logs showed at least one minute of subsequent task activity in 76 cases (\(67.9\%\)) and at least five minutes in 64 cases (\(57.1\%\)).
In the remaining 33 cases, participants neither submitted a reason nor initiated a conversation. They returned directly to the execution widget in 30 cases and ended the session with the task marked as complete in the other three.

The negative binomial regression showed that as the study progressed, the frequency of logged stuck points decreased significantly (\(\mathrm{IRR} = 0.860, p < .001\)).
From Week 1 to Week 2, the number of task sessions started decreased from 437 to 380, and the number of newly entered tasks from 311 to 256. Logged stuck points declined more sharply, from 110 to 35, which may reflect a reduction in task-related difficulties, a reduced tendency to log stuck points, or both.
During the interviews, participants described distinct use cases around the stuck points, including clarifying underlying challenges that they had not recognized, expressing emotions and venting struggles, as well as adjusting task strategies.

\textbf{\textit{Clarifying underlying challenges}}:
Participants shared that the conversations around the stuck points helped them notice and gain clarity on their task progress (\(n = 5\)).
For instance, P9 noticed that they had initially described the difficulty broadly as ``\textit{the task was too difficult and complex, and I did not know where to do the next step}'' but later recognized the underlying challenge was ``\textit{I knew what I wanted to write, but I did not know how to elaborate on it}.'' P9 attributed this finding to the follow-up questions from the AI agent:
\begin{quote}
    ``\textit{I feel that as I talked with the AI, my points of stuckness became more and more specific. […] It mentioned identifying the key points of this section, so I started thinking along those lines and realized that I actually wasn’t very clear about them.}''
\end{quote}

This suggests that the conversation helped P9 examine what remained unclear in their own understanding, rather than simply perceiving the task as difficult.

These conversations also prompted participants to re-examine what they were thinking while working on a task. As an example, P19 had already recognized their tendency toward perfectionism and developed a principle of ``\textit{finishing the task first and refining it afterwards.}'' However, holding this awareness with a coping strategy in mind did not mean they could consistently notice and act on it in situ. For P19, the conversation around stuck points created an opportunity to notice when they had drifted from this principle and to reorient toward the mindset they had intended to maintain:

\begin{quote}
    ``\textit{When I actually start doing the task, a lot of thoughts happen almost unconsciously. If I am only talking to myself or reminding myself, it is hard to pull myself back right away. What I found useful about the software is that it could help me become aware again when I had unconsciously fallen into that perfectionist state, and remind me of the mindset I had wanted to maintain.}''
\end{quote}

However, clarifying a challenge did not necessarily lead to a workable solution. P12 recognized that the barrier was a specialized UI-design problem, but the agent offered a generic suggestion rather than the domain-specific guidance they needed.

\textbf{\textit{Expressing emotions}}:
In addition to supporting reflection on the task itself, stuck-point interactions offered an entry point for participants to describe their feelings and emotional states (\(n = 8\)).
In P13's case, specifying what was blocking their task progress and further analyzing the reasons behind these blocks allowed them to step back from immediate emotions, recognizing and reflecting on what they were experiencing:

\begin{quote}
    ``\textit{When the AI asked me to describe how I was feeling at that moment, it was basically prompting me to realize that I had gotten caught up in that emotion. For me, once I put the emotion into words, I had probably already recognized that it was an emotional issue. From there, I could first acknowledge the emotion, try to make peace with it, and then gradually calm down.}''
\end{quote}

However, the agent sometimes showed limited understanding of participants' circumstances and failed to ease their negative emotions. After P1 explained their anger about not receiving a place in a physical-education course needed for graduation, the agent asked them to explain again and suggested checking for additional places even though enrollment had closed, leaving P1 more frustrated.

\textbf{\textit{Adjusting task strategies}}:
When participants discussed stuck points with the AI agent, their conversations about current task demands, cognitive and emotional states, and working styles also led to potential workarounds that could help them address difficulties and move forward (\(n = 9\)).
For example, P14 was stuck on an urgent task with their thesis defense approaching, and their discussions with the agent around timing and priorities helped them decide that preparing the defense slides did not require immediate attention:

\begin{quote}
``\textit{I thought I had to get it done, so I kept putting pressure on myself. But I was also dealing with other pressures in my life, including financial strain, and I could not focus on my defense slides. Then it said I could wait until things were a little more stable. I realized that I probably still had some time and that it was okay. So I put it aside for a while and dealt with the other things first.}''
\end{quote}

In another example, P3 had lots of work left to finish before an assignment deadline but was already feeling very tired. The agent's suggestion of raising the computer and completing the remaining work while standing offered an alternative that the participant had not thought about before, which they later extended to other situations to deal with work fatigue:

\begin{quote}
``\textit{I knew that if I took a break, I might fall asleep or spend too long on my phone and end up not finishing it. The longer I rested, the more likely I was to lose momentum and not want to continue. So I followed its suggestion. I had not thought of setting up a higher work surface and finishing it while standing. I ended up finishing it quite quickly, so the suggestion was helpful.}''
\end{quote}

In other cases, participants and the agent discussed how to handle similar situations in the future. 
For instance, P13 had forgotten a task while mindlessly scrolling on their phone, and the agent suggested writing the task on a sticky note and attaching it to the back of the phone. P13 described how they adapted the idea to their own practices:

\begin{quote}
``\textit{I thought the suggestion was pretty good, but I did not put the note on the back of my phone case because it would be uncomfortable to hold. [...] I would take a photo [of the reminder] and save it in my gallery as a reminder, or put it in my notes app. But I would still save it somewhere I could easily see it.}''
\end{quote}

\subsubsection{\textbf{Task Reflection: Data Exploration From Visualization to Conversation}}
Logs associated with the reflection mode showed that across the study, participants accessed the daily reflection view 1,213 times and the weekly reflection view 66 times. On average, each participant accessed the daily view 3.94 times per day (\textit{SD} = 3.58, range = 0.64--15.00) and the weekly view 1.50 times per week (\textit{SD} = 1.60, range = 0--5.50). These totals included repeat views caused by switching dates or moving between the daily and weekly views.
Over the full 14-day study, participants averaged 10.09 conversations with the AI agent in the daily reflection view (\textit{SD} = 4.31, range = 4--20) and 1.18 in the weekly reflection view (\textit{SD} = 1.22, range = 0--5). Daily and weekly conversations contained an average of 3.59 and 3.77 participant messages, respectively. Of these messages, 26.3\% in daily reflection and 30.6\% in weekly reflection were AI-recommended quick responses, with the remainder written by participants in their own words.

During the interviews, participants shared how they navigated the reflection mode with the visualization of their task data, AI highlights, as well as ``conversational data exploration''--- reviewing the visualizations while asking the AI agent to help interpret behavior patterns and reconstruct task contexts. Below, we report the instances regarding these findings.

\textbf{\textit{Insights from visualizations paired with AI highlights}}:
Participants described using the reflection view to check how much time they had spent on individual tasks or applications (\(n = 15\)). For P15, viewing task completion alongside time spent raised a question of whether spending more time on tasks had actually translated into progress.
With the AI-generated highlights of noteworthy information in the task data, participants were able to discover patterns that they had not previously identified, including some that contrasted with their prior understanding. In P3’s weekly reflection, for instance, the AI noted 1--5 p.m. as the period with the most concentrated use of work-related applications. This differed from P3's previous belief that they worked primarily at night and were less productive during the day, and further encouraged the participant to reconsider how to make the best of their time:
\begin{quote}
    ``\textit{I had always thought that I mainly worked from around 10 p.m. to 2 a.m. […] Seeing that I had also spent so much time working between 1 and 5 p.m. made me feel that maybe I wasn’t procrastinating as much as I thought. I used to think I couldn’t really get much done during the day, so starting later didn’t seem to matter. Now that I know I can actually get things done in the afternoon, I’m more willing to start a little earlier.}''
\end{quote}

Reconsidering their assumptions about daytime productivity made P3 more willing to start work earlier.

Although all participants tracked their moods daily, they rarely revisited these records. One exception was P11, who noticed that they became more irritable as a weekly deadline approached. P10 found it difficult to choose a rating because the scale did not distinguish among low mood, anxiety, and fear. This ambiguity limited the insights P10 could draw from the records.

\textbf{\textit{Insights from conversational data exploration}}:
At the same time, interaction with the reflection view often involved more than viewing visualizations and AI-generated messages; participants moved back and forth between the two, initiating conversations with the AI agent to actively explore and evaluate their task engagement. For example, P15 was concerned that time spent on photo editing had drawn too much attention away from their main task and shared this concern with the agent during reflection. In response, the agent referred to the recorded use of Xingtu (a photo-editing application), providing P15 with a concrete basis for reassessing how much time they had actually spent on the activity:

\begin{quote}
    ``\textit{I felt that [photo editing] was kind of something I shouldn’t really be spending time on. […] I originally thought I might have spent two or three hours on it, but then I saw that [MetaPlan recorded] only 52 minutes in Xingtu. So I felt that was actually acceptable.}''
\end{quote}

Participants reported that they brought questions about their activity records to reflection conversations and that the AI agent often asked questions or followed up on their discoveries with related prompts. They used these exchanges to explore patterns in task initiation (P2), reflect on completed versus incomplete tasks (P1, P15), identify outliers (P19), and reconstruct task contexts (P3, P17).
For example, during a weekly reflection, P2 asked when they had found it easiest to start tasks that week. The agent highlighted activity around 10 a.m. and from 3 to 7 p.m. ``\textit{After I saw those times, I would use them for tasks I found more demanding,}'' P2 recalled, citing writing papers and reading research articles as examples.
When the agent asked how P1 had completed their tasks despite several pauses, P1 explained that they listened to a novel when distracted and stopped the audio once they regained focus. In the interview, P1 noted, ``\textit{After that, I used this approach more often.}''

In another weekly reflection, P17 asked when they had made the most progress on their tasks. The agent highlighted 3--4 p.m. and 8--11 p.m. on the activity heatmap and asked whether any routines helped P17 get started at those times. In the interview, P17 recalled, ``\textit{When it asked, it occurred to me that I might have just finished dinner around then and felt a little less tired, a little more energetic.}''

In P3's case, the agent prompted them to consider how different work locations might affect their productivity over time. Recalling where they had worked in previous weeks, P3 realized that unfamiliar places worked well initially but became less effective as they became more familiar. When choosing where to work afterwards, P3 weighed familiarity alongside factors such as remaining time and travel cost:
\begin{quote}
    ``\textit{If I'm not working well in one place, I'll consider moving somewhere else. [\ldots] I first look at how much time I have left that day and whether it's worth spending time going somewhere else. For example, if I only have an hour left, spending twenty minutes getting there doesn't make much sense. Then I look for somewhere nearby that sounds good but that I haven't been to too much before, and I take my things there.}''
\end{quote}

However, participants sometimes found reflection less useful when insights were difficult to act on or suggestions were repetitive. P4, a medical student, attributed higher computer activity during shifts to fewer patients. They saw little practical value in discussing this pattern because patient numbers were beyond their control. P4 also wanted more varied suggestions, as the agent’s repeated advice to start with a tiny first step reduced their willingness to engage in daily reflection.

Overall, participants described using reflection conversations to explain patterns in their task records by recalling what was happening at the time (\(n = 15\)). However, these conversations were less useful when the agent repeatedly emphasized the same strategies or offered explanations that participants found difficult to act on.

\section{Discussion}
A prior co-design study involving university students with ADHD and ADHD experts identified design opportunities for GenAI to support metacognition in everyday task management~\cite{zhu2026scaffolding}. Building on this work, we developed MetaPlan to integrate support for task initiation, execution, and reflection in a single tool and evaluated it in a two-week field deployment. During the deployment, participants weighed suggested first steps against their preferred ways of starting tasks, used conversations when stuck to articulate barriers to progress, and revisited their activity records to identify work patterns and reconsider prior assumptions about how they worked.

\subsection{Reflecting on Metacognitive Experiences with GenAI Scaffolding}
Our findings showed increases in participants' self-reported scores for knowledge of cognition and regulation of cognition after two weeks of using MetaPlan. At the same time, the self-reported check-in ratings showed significant overall changes across the three time points in four of the five task-management items (next-step clarity, distraction awareness, task re-engagement, and reflection and adjustment), with higher mean ratings at later assessments. These perceived improvements may reflect opportunities to use task experiences to evaluate and adapt strategies. Reflective activities that involve identifying difficulties and planning responses can promote monitoring and regulation strategies~\cite{nuckles2020selfregulation}. Reviewing accumulated personal records can also help people recognize behavioral patterns and consider adjustments in light of their goals~\cite{li2010stage}. In MetaPlan, discussing current difficulties and reflecting on behavioral traces may have helped participants decide how to respond to immediate obstacles and adapt their task management strategies over time.

Ratings of task prioritization also increased, but the change was not statistically significant. Prioritization involves choosing among competing tasks and deciding when to pursue them~\cite{neal2017dynamic}. Although MetaPlan could prompt users to reconsider priorities during reflection, it offered no dedicated support for these decisions before task initiation. This indirect support may partly explain the observed result.

Alongside these self-reports, we also examined the interaction logs to understand how participants used MetaPlan when starting tasks, responding to difficulties, and reflecting on their work.
Of the first-step suggestions participants selected, over 60\% involved accessing task resources. Preparing the work environment was the next most common category. These choices suggest that the proposed steps often aligned with participants' goals and approaches by drawing on past input and task context. Repeated first-step suggestions may have helped participants identify how to begin their tasks.
In over half of the stuck-point conversations, participants described the difficulty in their own words before returning to the task widget. As participants explained during the interviews, situated conversations about reasons for feeling stuck helped them recognize recurring challenges, suggesting increased self- and task-awareness.
In reflection mode, participants were prompted to explore the patterns in their task behaviors with assistance from the AI agent.
Several participants reported unexpected observations about their own work rhythms, app usage, and work environments, which may have helped them reconsider their current approaches, suggesting possible gains in strategy awareness~\cite{flavell1979metacognition, zhu2026scaffolding}.

Our exploratory analyses found no statistically significant associations between participants' overall task completion rates and their post-study MAI-19 scores or Day~15 task-management ratings.
Completion rates count whether tasks were finished, but not how participants arrived at that outcome. A participant who becomes more aware of their own capacity might narrow a task's scope, redistribute it across several days, or abandon work that no longer seems worthwhile, each a sign of stronger regulation, yet each capable of lowering a completion percentage.
Prior work makes a similar point about screen-time metrics, arguing that such measures are interpretable only alongside users' purposes and the processes through which they regulate their behavior~\cite{li2024stayfocused}. For MetaPlan, this suggests that task completion data are most informative when read together with
what happened inside the tasks.

\subsection{Implications for GenAI in Task Management Support for ADHD}
\subsubsection{\textbf{Enhancing Step Clarity From Task Contexts}}
In our study, participants' reported gains in task awareness and step clarity emerged not only from receiving suggestions, but also from evaluating and extending these suggestions to fit their own ways of working. Such observations occurred frequently when we examined their reactions to the first-step suggestions and interactions when they felt stuck.
This showed that AI-generated suggestions function less as instructions than as contextual hints or points of reference: comparing a proposed step with one's own intended approach surfaces what that approach is for, which itself is a form of clarity~\cite{tankelevitch2024metacognitive}.

Where a suggestion diverges from a user's expectations or practice, the AI agent can support users in articulating what their own approach is intended to achieve, in some cases, supplementing contextual information around the tasks---available resources, step sequence, and physical environments.
Prior work has explored how human--AI conversation can help users articulate their views on specific aspects of a decision and discuss disagreements~\cite{ma2025deliberation}. Task-management tools could draw on this approach to focus questions on the aspect users wish to examine, such as the sequence of actions. For example, a user who prefers discussing a task with GPT before opening a design application could be asked, ``What does that discussion help you work out before you begin?'' Reflecting on the purpose of a preferred strategy could help users assess whether it meets their current task needs. Research on metacognitive support in AI-assisted design similarly found that reflective questions helped designers clarify their intentions and reconsider task requirements~\cite{gmeiner2025metacognitive}.

Our findings also suggested that acceptance is an incomplete measure of whether AI suggestions are effective. A suggestion that prompts a user to articulate why a different approach suits their situation better may support metacognitive engagement more than one adopted without deliberation~\cite{konradt2026making,chi2014icap}. Evaluations of such systems might therefore attend to whether suggestions prompt users to examine and articulate their own approaches, not only to how often those suggestions are taken up.

\subsubsection{\textbf{Balancing Visual \& Natural Language Support in Sense-making}}
By pairing visualizations of task traces with AI-assisted dialogue, MetaPlan offered a way to support participants in exploring patterns in their tasks and work routines.
Participants asked the agent to interpret what they were seeing, recall details they had forgotten, and connect patterns to the circumstances that produced them. Several encountered observations about their work rhythms, application use, and work environments that ran counter to what they had assumed. Through this process, participants revised prior beliefs about how they worked and reassessed task scope and stopping points.

Part of what made this pairing effective may lie in the medium itself. Visualizations render behavior as quantities and positions, but people tend to organize their understanding of their own experience in language~\cite{bruner1991narrative}. Translating a chart into natural language conversations can lower the burden of interpretive work~\cite{wang2025vizta}. In these interactions, metacognitive knowledge is articulated rather than plotted.

Nevertheless, this has a design consequence. If meaning is supplied through articulation rather than carried by the trace, then systems should distinguish what they have recorded from any interpretation of it, leaving room for users to add context and shape how a pattern is read. This distinction is particularly relevant to ADHD task management, given concerns that technologies can reinforce deficit-oriented perspectives by treating deviations from neurotypical behavioral standards as problems to be mitigated~\cite{spiel2022adhd}. For example, a task remaining incomplete across several days could be presented without assuming that it reflects ineffective task management. AI conversation could help users consider whether the task's scope or completion criteria had changed and bring in other relevant context. Subsequent suggestions could build on users' interpretations of the pattern and what, if anything, they wish to change.

\subsubsection{\textbf{Considering Emotional Experiences in Task Regulation Support}}
Prior research has linked emotion dysregulation to ADHD, highlighting the need for support~\cite{bodalski2023adhd, zhu2026scaffolding}. Although participants in our study rarely revisited the records of their moods, this does not indicate that emotional awareness was unimportant to them. Instead, we found that participants frequently expressed and reflected on their emotions through interacting with AI, particularly when reporting what had blocked their progress. This suggests that emotional awareness may be better supported in the moments where emotion is actually at stake than through separate, periodic recording detached from the task context.
P10 struggled to choose a label that matched their mood. The conversation window gave participants more space to articulate their feelings.
The conversation log in our study showed that participants consistently considered their emotional states alongside task demands when adjusting priorities, which informed their choice of how to respond. This is consistent with Efklides' view of affect and metacognitive experiences as interacting components of self-regulation~\cite{efklides2011interactions}.

Future designs could therefore invite users to reflect on how an expressed emotion relates to their current task experience. For example, when a user feels overwhelmed, prompts could help them identify what feels most demanding and whether the pressure relates to the task itself, competing responsibilities, or concerns about the outcome. If users wish to consider changes, dialogue could help them evaluate how adjusting the task's scope or priority might affect both their emotional burden and their task goals. Whether an adjustment is useful may depend on the user’s circumstances, consistent with research on regulatory flexibility~\cite{bonanno2013regulatory}. Exploring such adjustments could remain optional, allowing users to continue expressing their feelings without having to make a task decision~\cite{peters2018designing}.

\section{Limitations and Future Work}
Our study examined participants' experiences with MetaPlan and changes in their self-reported metacognitive awareness and task-management abilities. The absence of a control condition limits the extent to which these changes can be attributed to MetaPlan. In addition, self-reports and retrospective accounts may not fully capture how participants applied strategies during task execution~\cite{veenman2011alternative}. Although interviews and interaction records documented instances of reflection and reported strategy adjustments, we did not directly assess whether participants put these adjustments into practice, sustained their use over time, or applied them to other tasks. Whether these adjustments led to lasting changes in task regulation therefore remains unclear.

Additionally, task-completion and support records depended on participants entering tasks, marking completion, and initiating interactions. These records offered limited insight into participants' experiences when they did not use support, including any difficulties they encountered, how they responded, and their reasons for non-use. Prior research on personal tracking identifies several reasons for lapses, including forgetting, tracking effort, and changing needs~\cite{epstein2015lived}. Interviews added context but did not provide a complete account of these experiences.

Our study required participants to have used a paper-based or digital task-management tool at least once a week during the previous three months and to spend an average of at least four hours a day studying or working on a Windows computer. Our findings may therefore be less applicable to students who use task-management tools less frequently. Additionally, participants differed in their use of ADHD medication and in the presence of co-occurring conditions (Table~\ref{participants_demographics}). We did not examine whether their experiences with MetaPlan differed across these characteristics.

Future studies could use longer deployments and follow-up assessments to examine how participants apply and adapt strategies discussed with MetaPlan~\cite{zimmerman2002becoming}. Drawing on task-specific assessments of self-regulation~\cite{cleary2012assessing}, researchers could use brief questions before and after selected task sessions to compare intended strategies with reported actions and perceived outcomes. These questions would also address why a strategy was not attempted or was considered unhelpful. Revisiting these strategies in later tasks could reveal how participants retain, revise, or abandon them, including when they do not consult AI. Interviews could then explore how changing needs, alternative ways of managing difficulties, and interaction effort shape support use, including among participants who reduce or discontinue use~\cite{epstein2015lived,tankelevitch2024metacognitive}. The same interviews could examine whether participants feel free to seek, adapt, decline, or discontinue support~\cite{peters2018designing}.

\section{Conclusion}
We designed and evaluated MetaPlan, a task-management tool that uses GenAI to scaffold metacognition across task initiation, execution, and reflection among university students with ADHD. In a two-week field study with 22 participants, we observed increases in self-reported scores for knowledge of cognition and regulation of cognition, as well as in self-reported ratings for four of five task-management items. Participants evaluated and adapted AI suggestions, used dialogue to clarify difficulties, and interpreted behavioral traces in light of their own experiences. The findings suggest that GenAI scaffolding should let users choose when and how to reflect, ground reflection in behavioral traces and personal experience, and account for emotional states, fatigue, and practical constraints. Such scaffolding should support users' metacognition and agency by helping them interpret task difficulties, evaluate possible strategies, and decide for themselves how to proceed.


\clearpage
\appendix
\section{Check-in Items for Perceived Task-Management Abilities}
\label{app:task-management-check-in}
Table~\ref{tab:task-management-check-in} lists the five items participants rated on Days~1, 8, and 15.

\begin{table}[!htb]
    \centering

    \caption{Five-item check-in on perceived task-management abilities.}
    \label{tab:task-management-check-in}
    \Description{Five self-report items covering task prioritization, next-step clarity, monitoring, re-engagement, and reflection and adjustment. The note describes the administration schedule, response scale, separate item analyses, and translation from Chinese.}
    \normalsize
    \renewcommand{\arraystretch}{1.28}
    \begin{tabularx}{\linewidth}{@{}>{\centering\arraybackslash}p{0.75cm}>{\raggedright\arraybackslash}X@{}}
        \toprule
        \textbf{Item} & \textbf{Statement} \\
        \midrule
        1 & I can identify the study or work tasks that are currently most important to me and need to be prioritized. \\
        \addlinespace[6pt]
        2 & When faced with a task I need to complete, I can usually identify a clear next step that is easy to start. \\
        \addlinespace[6pt]
        3 & While working on a task, I can recognize when I become distracted, get stuck, procrastinate, or drift away from the task I intended to do. \\
        \addlinespace[6pt]
        4 & When I get stuck, procrastinate, or become distracted, I can find a way to move forward with the task again. \\
        \addlinespace[6pt]
        5 & Whether or not I complete a task, I can explain the main reasons for the outcome and adjust my plans for the next steps accordingly. \\
        \bottomrule
    \end{tabularx}

    \par\smallskip
    \parbox{\linewidth}{\footnotesize\raggedright
        \textit{Note.} Participants completed the five-item check-in on Days~1, 8, and 15. Responses ranged from 1 (not at all true of me) to 5 (very true of me). Each item was analyzed separately.
        \par\smallskip
        The items were administered in Chinese. English translations are provided in the table.
    }
    
\end{table}

\newpage
\section{Task Completion and Self-report Associations}
\label{app:completion-associations}
Table~\ref{tab:completion-associations} reports the seven correlations between task completion rates and the post-study measures.

\begin{table}[!htb]
    \centering
    
        \caption{Exploratory associations of overall task completion rates with post-study MAI-19 scores and Day~15 task-management ratings.}
        \label{tab:completion-associations}
        \Description{A table of correlations between overall task completion rates and seven self-report measures for 22 participants. Rows are grouped into two post-study MAI-19 subscales and five Day 15 task-management ratings. Columns report Spearman correlation coefficients and unadjusted p-values from two-sided permutation tests. Correlations range from -0.168 to 0.314. All Holm-adjusted p-values are 1.000, so none of the associations is statistically significant.}
        \normalsize
        \setlength{\tabcolsep}{3pt}
        \renewcommand{\arraystretch}{1.28}
        \begin{tabularx}{\linewidth}{@{}>{\raggedright\arraybackslash}Xrr@{}}
            \toprule
            Self-report measure & \shortstack[r]{Spearman\\\(r_s\)} & \shortstack[r]{Unadjusted\\\(p\)} \\
            \midrule
            \multicolumn{3}{@{}l}{\textbf{Post-study MAI-19}} \\
            Knowledge of cognition & \(.210\) & \(.346\) \\
            Regulation of cognition & \(.191\) & \(.396\) \\
            \addlinespace
            \multicolumn{3}{@{}l}{\textbf{Day~15 task-management ratings}} \\
            Task prioritization & \(.067\) & \(.768\) \\
            Next-step clarity & \(-.168\) & \(.454\) \\
            Distraction awareness & \(.057\) & \(.800\) \\
            Task re-engagement & \(.314\) & \(.156\) \\
            Reflection and adjustment & \(-.113\) & \(.615\) \\
            \bottomrule
        \end{tabularx}

        \par\smallskip
        {\footnotesize\raggedright
        \textit{Note.} \(N = 22\). Reported \(p\)-values are from two-sided permutation tests. All Holm-adjusted \(p\)-values were 1.000.\par}
    
\end{table}

\section{MAI-19 Items and Reliability Estimates}
\label{app:mai-adaptation}

Table~\ref{tab:mai-adaptation} compares the original and adapted items. Table~\ref{tab:mai-reliability} reports reliability estimates for both subscales.
\begin{table*}[tp]
\centering
\caption{Original and adapted MAI-19 items.}
\label{tab:mai-adaptation}
\Description{The table pairs each of the 19 original MAI items with its task-management adaptation. Items 1 to 8 cover knowledge of cognition and items 9 to 19 cover regulation of cognition. For example, an item about knowing what a teacher expects becomes a statement about knowing a task's requirements, such as what to deliver. The adapted items were administered in Chinese and are shown in English.}
\footnotesize
\setlength{\tabcolsep}{5pt}
\begin{tabularx}{\linewidth}{@{}c>{\raggedright\arraybackslash}p{0.39\linewidth}>{\raggedright\arraybackslash}X@{}}
    \toprule
    \textbf{Item no.} & \textbf{Original item} & \textbf{Adapted item} \\
    \midrule
    \multicolumn{3}{@{}l@{}}{\textbf{Knowledge of Cognition}}\\*
    \addlinespace[1pt]
    1 & I know what kind of information is most important to learn. & I know what kinds of information are most important when completing a task. \\
    \addlinespace[1pt]
    2 & I know what the teacher expects me to learn. & I know the specific requirements of a task (e.g., what needs to be delivered). \\
    \addlinespace[1pt]
    3 & I have control over how well I learn. & I feel that I can control the quality of my task completion. \\
    \addlinespace[1pt]
    4 & I am a good judge of how well I understand something. & I can accurately judge how thoroughly I understand the task content. \\
    \addlinespace[1pt]
    5 & I am aware of what strategies I use when I study. & I am aware of the strategies I use when working on tasks. \\
    \addlinespace[1pt]
    6 & I find myself using helpful learning strategies automatically. & I often use helpful task strategies without deliberate thought (e.g., first listing the steps I need to take). \\
    \addlinespace[1pt]
    7 & I can motivate myself to learn when I need to. & When I need to complete a task, I can motivate myself to do it. \\
    \addlinespace[1pt]
    8 & I know when each strategy I use will be most effective. & When working on tasks, I know which approach will be more effective in a given situation. \\
    \addlinespace[7pt]
    \multicolumn{3}{@{}l@{}}{\textbf{Regulation of Cognition}}\\*
    \addlinespace[1pt]
    9 & I think about what I really need to learn before I begin a task. & Before starting a task, I think about which aspects are most important and need to be clarified first. \\
    \addlinespace[1pt]
    10 & I set specific goals before I begin a task. & Before starting a task, I set clear and specific goals for myself. \\
    \addlinespace[1pt]
    11 & I try to translate new information into my own words. & When new task-related information arises, I try to restate it in my own words. \\
    \addlinespace[1pt]
    12 & I use the organizational structure of the text to help me learn. & I use the structure of the task materials to help me understand and process the task content (e.g., headings, the order of steps, or lists of key points). \\
    \addlinespace[1pt]
    13 & I ask myself if what I'm reading is related to what I already know. & While working on a task, I ask myself whether the information I am looking at is consistent with my existing understanding of the task. \\
    \addlinespace[1pt]
    14 & I periodically review to help me understand important relationships. & I regularly review the task content to help me understand important relationships among its different parts (e.g., connections between pieces of content). \\
    \addlinespace[1pt]
    15 & I summarize what I've learned after I finish. & After completing a task, I summarize the key things I learned from it. \\
    \addlinespace[1pt]
    16 & I ask myself if I learned as much as I could have once I finish a task. & After completing a task, I ask myself whether I have gained as much as possible from it. \\
    \addlinespace[1pt]
    17 & I change strategies when I fail to understand. & When I realize that I have not understood something clearly during a task, I change my strategies. \\
    \addlinespace[1pt]
    18 & I re-evaluate my assumptions when I get confused. & When I feel confused about a task, I re-examine my initial understanding or judgment. \\
    \addlinespace[1pt]
    19 & I stop and go back over the new information that is not clear. & When new task-related information is unclear, I stop and review it. \\
    \bottomrule
\end{tabularx}
\par\smallskip
\parbox{\linewidth}{\raggedright \textit{Note.} The adapted items were administered in Chinese and are presented here in English. Both assessments used the same instructions and five-point response scale: 1 (``does not describe me at all''), 2 (``does not describe me very well''), 3 (``unsure''), 4 (``describes me fairly well''), and 5 (``describes me very well''). Scores range from 1 to 5, with higher scores indicating greater self-reported metacognitive awareness. No items were reverse-scored.}
\end{table*}

\begin{table*}[tp]
    \centering
    
        \caption{Reliability estimates for the adapted MAI-19 subscales.}
        \label{tab:mai-reliability}
        \Description{For the eight knowledge of cognition items, Cronbach's alpha was 0.42 at pre-study and 0.48 at post-study, and maximum-likelihood person-separation reliability was 0.47 and 0.53, respectively. For the eleven regulation of cognition items, Cronbach's alpha was 0.74 and 0.60, and person-separation reliability was 0.76 and 0.62, respectively.}
        \footnotesize
        \setlength{\tabcolsep}{6pt}
        \begin{tabularx}{\linewidth}{@{}Xccccc@{}}
            \toprule
            & & \multicolumn{2}{c}{Cronbach's \(\alpha\)} & \multicolumn{2}{c@{}}{MLE person-separation reliability} \\
            \cmidrule(lr){3-4}\cmidrule(l){5-6}
            Dimension & Items & Pre-study & Post-study & Pre-study & Post-study \\
            \midrule
            Knowledge of cognition & 8 & .42 & .48 & .47 & .53 \\
            Regulation of cognition & 11 & .74 & .60 & .76 & .62 \\
            \bottomrule
        \end{tabularx}

        \par\smallskip
        \parbox{\linewidth}{\raggedright\textit{Note.} \(N = 22\) at both assessments. In the pre-study MRCML model, the estimated correlation between knowledge of cognition and regulation of cognition was close to 1, suggesting that they were difficult to distinguish in the pre-study data.}
    
\end{table*}

\section{Core Prompts and Model Settings}
\label{app:ai-prompts-settings}

Table~\ref{tab:ai-core-prompts} presents condensed English translations of the Chinese prompts for MetaPlan's three student-facing functions. Braces mark inputs supplied by MetaPlan. Table~\ref{tab:ai-generation-settings} lists the model settings.\par

\begin{table*}[tp]
    \centering
    \caption{MetaPlan's main prompts for first-step suggestions, stuck-point dialogue, and reflection highlights.}
    \label{tab:ai-core-prompts}
    \Description{The three rows present the instructions for generating first steps, responding when a student feels stuck, and highlighting activity patterns for reflection.}
    \footnotesize
    \setlength{\tabcolsep}{5pt}
    \renewcommand{\arraystretch}{1.12}
    \begin{tabularx}{\linewidth}{@{}l>{\raggedright\arraybackslash}X@{}}
        \toprule
        \textbf{Function} & \textbf{Prompt} \\
        \midrule
        First-step suggestions &
        Suggest two small, concrete actions the student could take to begin \{\emph{task title}\} or, if provided, \{\emph{current subtask}\}. When \{\emph{previously chosen first steps}\} are available, draw on the student's choices for similar tasks. Pair each action with a few words of encouragement. \\
        \addlinespace[4pt]
        Stuck-point dialogue &
        Use \{\emph{current task}\} and \{\emph{reported reason for feeling stuck}\} to decide whether the student needs help with a practical obstacle, a question to clarify what happened, or space to describe how they feel. If clarification would help, ask one short, open-ended question about the moment they got stuck. When offering a suggestion, give one concrete option tied to the task and phrase it as an invitation. \\
        \addlinespace[4pt]
        Reflection highlights &
        Choose one pattern worth exploring in \{\emph{activity records}\} and point to the chart that shows it. For example, look for a task the student returned to after getting stuck or one that remained unfinished across several days. Invite the student to say what stands out to them. Leave room for their account of what happened. \\
        \bottomrule
    \end{tabularx}
\end{table*}

\begin{table*}[tp]
    \centering
    \caption{Models and generation settings used in MetaPlan.}
    \label{tab:ai-generation-settings}
    \Description{First-step suggestions and reflection summary extraction use the Mini model at a temperature of 0.3, with limits of 100 and 400 tokens respectively. Stuck-point dialogue and daily and weekly reflection use the Pro model at a temperature of 0.8 with an 800-token limit.}
    \footnotesize
    \setlength{\tabcolsep}{5pt}
    \renewcommand{\arraystretch}{1.12}
    \begin{tabularx}{\linewidth}{@{}>{\raggedright\arraybackslash}Xlrr@{}}
        \toprule
        \textbf{Function} & \textbf{Model} & \textbf{Temperature} & \shortstack[r]{\textbf{Max. output tokens}\\(Chat Completions)} \\
        \midrule
        First-step suggestions & \texttt{doubao-seed-2-0-mini-260215} & 0.3 & 100 \\
        Stuck-point dialogue & \texttt{doubao-seed-2-0-pro-260215} & 0.8 & 800 \\
        Daily and weekly reflection & \texttt{doubao-seed-2-0-pro-260215} & 0.8 & 800 \\
        Extraction of reflection summaries and intended strategies & \texttt{doubao-seed-2-0-mini-260215} & 0.3 & 400 \\
        \bottomrule
    \end{tabularx}
\end{table*}

\end{document}